\documentclass[prb,superscriptaddress,twocolumn,amssymb,
 aps]{revtex4-1}
\usepackage[utf8]{inputenc}
\usepackage[T1]{fontenc}
\usepackage{amsmath}
\usepackage{graphicx}
\usepackage{dcolumn}
\usepackage{bm}
\usepackage{epstopdf}
\usepackage{float} 
\usepackage{color}
\usepackage{tikz}
\usepackage{makecell}
\usepackage{amssymb}
\usepackage[normalem]{ulem}
\usepackage{hyperref}
\usepackage{gensymb}
\usepackage[dvipsnames]{xcolor}
\usepackage{soul} 

\usepackage[makeroom]{cancel} 

\def\beq {\begin{equation}}
\def\eeq {\end{equation}}
\def\beqar {\begin{eqnarray}}
\def\eeqar {\end{eqnarray}}
\def\w {\omega}
\def\Im {\textrm{Im}}

\newcommand{\bra}[1]{\langle #1|}
\newcommand{\ket}[1]{|#1\rangle}

\newcommand{\lsi}{LSI, CNRS, CEA/DRF/IRAMIS, \'Ecole Polytechnique, Institut Polytechnique de Paris, F-91120 Palaiseau, France}
\newcommand{\etsf}{European Theoretical Spectroscopy Facility (ETSF)}
\newcommand{\soleil}{Synchrotron SOLEIL, L'Orme des Merisiers, Saint-Aubin, BP 48, F-91192 Gif-sur-Yvette, France}
\newcommand{\rennes}{Univ Rennes, ENSCR, CNRS, ISCR-UMR 6226, F-35000 Rennes, France}

\begin{document}

\title{Analytical diagnosis of $GW$ approximations: the asymmetric Hubbard dimer}
\author{Jean Goossaert}
\affiliation{\rennes}
\affiliation{\lsi}
\affiliation{\etsf}

\author{Vitaly Gorelov}
\affiliation{\lsi}
\affiliation{\etsf}

\author{George Volonakis}
\affiliation{\rennes}

\author{Matteo Gatti} 
\affiliation{\lsi}
\affiliation{\etsf}
\affiliation{\soleil}

\begin{abstract}
The $GW$ approximation to the self energy within many-body perturbation theory  successfully predicts energy levels and band structures of many molecules and materials. In practice, however, the ingredients of perturbative $GW$ calculations  are chosen according to different recipes, producing many flavors whose relative accuracy is poorly assessed, mainly because  the individual error sources are difficult to disentangle. Here, we investigate the behavior of different $GW$ approximations for the asymmetric Hubbard dimer as a function of the Hubbard interaction $U$ and the difference in on-site potentials between the two sites $\Delta v$.
We derive analytical expressions for the $GW$ self-energy 
in terms of model parameters and physical observables. In particular, we find that $GW$ corrections depend quadratically on the site-occupation differences,  explaining the large impact of the zero-order mean-field starting points. Neither the exact site occupations nor the exact test-charge-test-charge screened interaction $W$ improve the results. Rather, a fine balance between individual approximations proves necessary for the accuracy of quasiparticle energies. 
The $GW$ approximation performs better when larger flexibility is given to the self-energy in terms of its ingredients, in particular by allowing spin-symmetry breaking. The best screened potential for the $GW$ self-energy is obtained with the test-charge-test-electron screened interaction  built
using the exact exchange-correlation kernel of time-dependent density functional theory.
\end{abstract}

\maketitle

\section{Introduction}

Computational materials design chases the dream of discovering materials and tailoring their properties to optimise device functionalities, even before fabrication.
A central challenge is to predict electronic energy levels and their alignment at heterointerfaces, known as band offset, which governs charge separation and transport in multilayer devices such as solar cells\cite{PV_book}.
This, however, poses two fundamental problems that are distinct manifestations of complexity.
First, realistic atomic structures of solids deviate in many respects from the idealised picture of perfectly periodic crystals with atoms fixed at precise positions \cite{Franciosi1996}.
Second, predicting energy levels requires determining both the ground state and the electronic excitations\cite{Onida2002} of many interacting electrons, a problem that is itself a paradigm of complexity.

Approximating directly the many-electron wave function is in principle possible, but rapidly intractable in practice due to the exponential growth of its size with the number of electrons.
Alternative strategies exploit the fact that we are generally interested in limited answers to specific questions, allowing  the problem to be reformulated in terms of quantities with a reduced number of degrees of freedom \cite{Kohn1999}. In all cases, approximations are unavoidable and their accuracy needs to be assessed. 
However, also this remains a difficult question: even in the best-case scenario, a gap inevitably remains between what is calculated and what is measured. Experimental techniques themselves often implicitly assume a simplified model for the interpretation of their results.
This persisting difficulty is illustrated by the significant discrepancies among the various computational approaches and the different experiments determining energy level alignments.
Considering the valence band offset for the simple GaP/Si(110) heterointerface as a case study, different electronic structure schemes\cite{Lorin2023,Hinuma2014, Romanyuk2013,Lazzouni1996,Dandrea1990,Qteish1992,Jingguang1994,Steiner2014} obtain values ranging from 0.29 to 0.70 eV, while  experimental results \cite{Katnani1983, Perfetti1984,Perfetti1984b} span between 0.6 eV and 0.95 eV.
For the polar GaP/Si(100) interface the range of reported experimental values\cite{Saive2018,Romanyuk2020,Romanyuk2021,Supplie2015,Sakata2008,Roychowdhury2017} of valence band offsets
is even larger, from 0.01 eV to 1.54 eV.
These large variations, partly due to differences in sample preparation conditions\cite{Supplie2018},
illustrate how the interpretation of experimental measurements is far from being trivial \cite{Niles1988,Romanyuk2020}.

An alternative route to benchmark approximations for the many-electron problem, often followed in quantum chemistry for small molecules, consists in comparing computational results against ``gold standard''  references, such as the CCSD(T) method \cite{Bartlett2007,Bruneval2021,Krause2015}. 
For simple atoms, like hydrogen or helium, many observables can be even computed exactly \cite{Li2017,Li2019}.
However, for electronic excitations in solids this benchmark strategy is less practiced: excitation spectra are intrinsically more difficult to compare and are still out of reach for accurate computational approaches for solids such as Quantum Monte Carlo methods \cite{Foulkes2001}. 
Besides molecules or materials, there also exist simple few-electron models,
such as 
the Hooke's atom \cite{Coe2008,Kalita2021},
the spherium model \cite{Loos2009,Loos2010,Schindlmayr2013},
small Hubbard clusters or chains\cite{Verdozzi1995,Schindlmayr1997,Pollehn1998,vonFriesen2009,Atambo2026}, the 
Pariser-Parr-Pople model \cite{Kaasbjerg2010},
and the electron-boson model \cite{Langreth1970,Hedin1999,Zhou2016},
that are exactly, or almost exactly\cite{Ushveridze2019}, solvable for the properties of interest.
These models offer an ideal playground for developing and assessing computational methods, and for analysing and understanding their performance across different regimes.

In the present work we aim to benchmark widely used electronic structure methods for determining electronic levels, ranging from the Hartree-Fock approximation to the Kohn-Sham scheme of density functional theory and various flavors of many-body perturbation theory, against the exact solution of one of the simplest many-electron models. 
To this end, we consider the Hubbard model\cite{Hubbard1963} with two sites, commonly referred to as the Hubbard dimer. This model has been extensively employed in benchmark studies of approximate methods for various observables, both in the symmetric case\cite{Romaniello2009,Romaniello2012,Romaniello2021,Pavarini2021,DiSabatino2021,Mejuto-Zaera2022,Pavlyukh2024,ElSahili2024,Aryasetiawan2025,ElSahili2026}, where the two sites are equivalent, and in the asymmetric case \cite{Fuks2014,Carrascal2015,Carrascal2018,Vanzini2018,Ullrich2018,Deur2017,Deur2018,Fromager2020,Orlando2023,Kety2024,Lacombe2023,Giarrusso2023,Crisostomo2024,Loos2025}, where the two sites are at a different local potential.
Despite obviously being very far from any model of realistic interface, the asymmetric Hubbard dimer offers two key advantages.
First, beyond enabling a direct comparison with the exact solution, it allows a transparent and insightful framework of diagnosis for the performance of the different approximations.
Second, by tuning the model parameters, one can readily explore very different regimes resulting from the interplay between electron localization due to interactions, delocalization associated with kinetic energy minimisation, and asymmetry between the two sites. 

In Sec.~\ref{sec:exact} we introduce the asymmetric Hubbard dimer and highlight the physical relevance of the different regimes spanned by this simple model. 
In Sec.~\ref{sec:mean-field} we compare two prominent mean-field approaches, namely the Hartree-Fock approximation and the Kohn-Sham scheme, together with their hybrid combination.
In Sec.~\ref{sec:gw} we investigate the performance of several variants of the popular $GW$ approximation of many-body perturbation theory. 
In particular, we examine how the $GW$ results depend on the choice of the mean-field starting point and on the approximations employed to describe the screening of the interaction. 
By performing a detailed ``comparative anatomy'' study of $GW$-like approximations, we illustrate how, and why, the performance of the $GW$ approximation relies on a delicate balance between different physical ingredients entering the $GW$ self-energy. Notably, we find that even the use of exact quantities, such as the exact site occupations or the exact screened interaction, does not necessarily lead to an improvement of the results. 
The present study extends the conclusions previously drawn from analyses of the symmetric Hubbard dimer\cite{Romaniello2009,Romaniello2012,ElSahili2024,ElSahili2026} to the asymmetric case. 
An important distinction between the two cases is that in the symmetric dimer the site occupations are equal by construction, while the large-interaction limit constitutes a prototypical manifestation of static (i.e., left–right) correlation associated with degeneracy\cite{Helgaker2013}.
On the other hand, the asymmetric dimer offers a richer landscape, 
allowing one to assess, in generic non-degenerate situations, how the excitation energies depend on site-occupation differences and on the accuracy with which they are described by the different methods.

\section{The asymmetric Hubbard dimer}
\label{sec:exact}

The Hamiltonian of the asymmetric Hubbard dimer reads
\beq
   \hat H = -t\sum_{\sigma=\uparrow,\downarrow} (\hat{c}^\dagger_{1\sigma}\hat{c}_{2\sigma}+h.c) + U\sum_{i=1}^2 \hat{n}_{i\uparrow}\hat{n}_{i\downarrow} + \sum_{i=1}^2 v_i\hat{n}_i,
\label{eq:Hamiltonian_Hubbard}
\eeq
where $\hat{c}^\dagger_{i\sigma}$ and $\hat{c}_{i\sigma}$ are, respectively, creation and annihilation operators for electrons of spin $\sigma=\uparrow,\downarrow$ on site $i$, 
$\hat{n}_{i\sigma}=  \hat{c}^\dagger_{i\sigma}\hat{c}_{i\sigma}$ is the site- and spin-resolved number operator and $\hat{n}_{i}$ its spin-integrated counterpart. 
We consider the non-magnetic case (i.e., $S_z=0$) at half-filling, corresponding to the electron number $N=2$.
The first term of the Hamiltonian~\eqref{eq:Hamiltonian_Hubbard} represents the kinetic energy, expressed through the nearest-neighbour hopping amplitude $t$, the second term corresponds to the local (on-site) Hubbard interaction $U$ (which replaces the Coulomb interaction of real materials), and the final term is the site-dependent external potential, for which we set $v_1+v_2=0$.
We also  define $\Delta v = v_2-v_1 \ge 0$ and  set $t=1/2$.   
By expressing all energies in units of $2t$, the properties of the Hubbard dimer can be fully characterised by the pair of parameters $(\Delta v, U)$. 
The symmetric Hubbard dimer is retrieved for $\Delta v=0$.
In the following, for comparison purposes, we will also consider a generalisation of the Hamiltonian~\eqref{eq:Hamiltonian_Hubbard} 
to an asymmetric Hubbard tetramer, half-filled by 4 electrons, where the 4 sites are arranged into a 1D chain.
In that case, the external potential  is  equal to $-\Delta v/2$ for the two leftmost  sites and to  $\Delta v/2$ for the two rightmost sites.

\begin{figure*}
 \centering
    \includegraphics[width=1.0\linewidth]{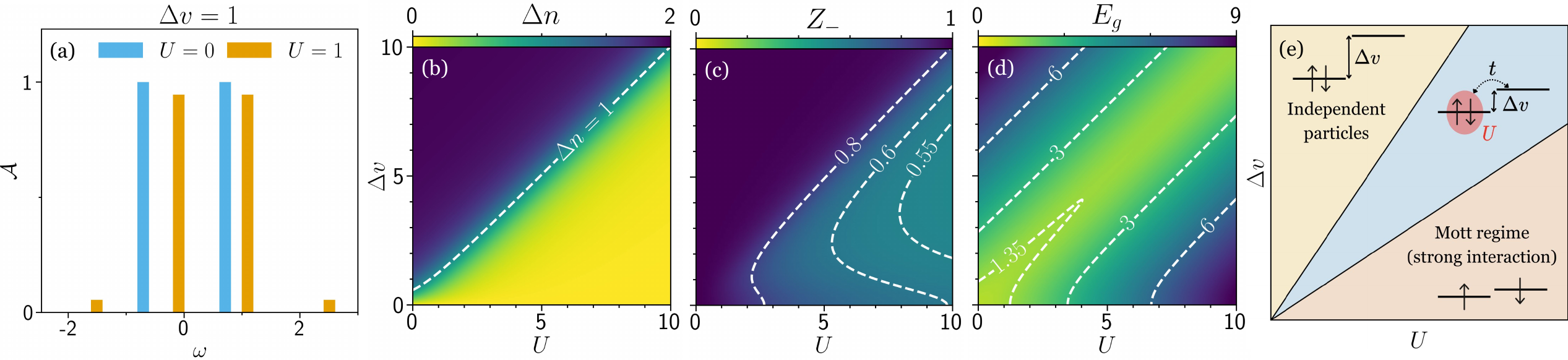}
    \caption {(a) Example of the exact spectral function in the non-interacting ($\Delta v=1, U=0$) and interacting ($\Delta v=1, U=1$) cases, (b) site occupation difference $\Delta n =n_1-n_2$, (c) QP weight, (d) HOMO-LUMO gap and (e) schematic representation of the different regimes of the asymmetric Hubbard dimer, as a function of $U$ and $\Delta v$.}
    \label{fig:ExactSpectral}
\end{figure*}

The diagonalisation of the Hamiltonian~\eqref{eq:Hamiltonian_Hubbard} gives a singlet ground-state with energy $E^{N=2}_0$, which depends on the parameters $(\Delta v, U)$. 
To characterise the electronic properties of the dimer, we focus on two observables that can be obtained from the ground-state wave function. 
The details of the calculation are provided in Appendix~\ref{app:exact}.
First, we determine the difference of occupations between the two sites,  $\Delta n=n_1-n_2$. With this definition\cite{Carrascal2015} $\Delta v \ge 0$ implies $\Delta n \ge 0$.
Second, we calculate the  spectral function $\mathcal{A}(\omega) = \sum_{i=1}^2 \mathcal{A}_{ii}(\omega)$, summed over the two on-site contributions, where $\mathcal{A}_{ii}(\omega)=\frac{1}{\pi}|\Im{G_{ii}(\omega)}|$ is obtained from the  on-site one-body Green's function $G_{ii}(\omega)$. The peaks of $\mathcal{A}(\omega)$ correspond to the removal and addition energies for occupied and empty states, respectively, which are given by $\varepsilon_h=E^{N=2}_0-E^{N=1}_h$ and $\varepsilon_e=E^{N=3}_e-E^{N=2}_0$. Here $E^{N=2\pm1}_{e/h}$ denotes the total energy of a state (not necessarily the ground-state) in which one electron has been added or removed. In materials, they correspond to the final states reached by inverse and direct photoemission experiments\cite{Onida2002,Huefner2003}, respectively.

In the absence of interaction, i.e., for $U=0$,
the Hubbard dimer has two spin-degenerate energy levels corresponding to the two peaks of the spectral function (see the light-blue bars in Fig.~\ref{fig:ExactSpectral}(a)): one is occupied by the two electrons while the other is empty. In quantum chemistry, these two states are usually called the highest occupied molecular orbital (HOMO) and lowest unoccupied molecular orbital (LUMO), respectively.
For increasing $\Delta v$, the  HOMO-LUMO separation grows and, for sufficiently large $\Delta v$ with respect to $U$, the two electrons localise on the same site resulting into $\Delta n = 2$ (see Fig.~\ref{fig:ExactSpectral}(b)).
In this regime each level is associated to a different site.

The Hubbard interaction $U\neq 0$ blurs this simple picture.
It tends to localize one electron per site, thus competing with the asymmetric potential $\Delta v$, which instead favors double occupancy. It also doubles the number of peaks in the spectral function of the Hubbard dimer, yielding two removal and two addition energies centered around $U/2$.
For not too large $U/\Delta v$, two of these peaks dominate (orange bars in Fig.~\ref{fig:ExactSpectral}(a)): they are the quasiparticle (QP) excitations, which can be continuously mapped onto the two peaks of the non-interacting limit.
The two smaller peaks, on the high-energy sides of the QPs, are satellites, a genuine signature of interaction.
The spectral weight $Z$ of the QP peaks, called renormalization factor, is therefore a direct measure of electronic correlation: $Z = 1$ in the non-interacting limit, while in general $Z \le 1$, the remaining weight $1-Z$ being carried by the satellites.
For symmetry reasons, the occupied and empty QP peaks have the same renormalization factor, $Z_- = Z_+$.
Fig.~\ref{fig:ExactSpectral}(c) illustrates the competition between $U$ and $\Delta v$ through the variation of $Z_-$.

The most interesting regime is the intermediate situation where $\Delta v \sim U$, which most clearly reflects the competition between the two parameters.
In this case, the QP weight is $\sim 0.8$, close to the typical renormalization factors, ranging between 0.6 and 0.8, found in the valence bands of standard semiconductors and metals \cite{Huotari2010,Aryasetiawan1998}.
Moreover, for $\Delta v = U \gtrsim 0.5$ the occupation difference is $\Delta n \to 1$: while one electron occupies the first site, the second electron hesitates between the same or the other site.

For sufficiently large $U/\Delta v$, instead, double occupations become unfavorable and both sites tend to be equally occupied: $\Delta n \to 0$. For $U\to\infty$ the system becomes a Mott insulator where $Z_{\pm}=0$: all the spectral weight resides on the satellites.

A schematic representation of the different regimes of the Hubbard dimer is displayed in Fig. ~\ref{fig:ExactSpectral}(e), where the lines separating the three regimes are  for illustrative purposes only.

In the following, we will focus on the gap $E_g= \varepsilon_+-\varepsilon_-$, which is defined as the difference between the LUMO and HOMO QP peak energies in the spectral function. We will benchmark different approaches against the exact result across the $(\Delta v, U)$ parameter space.
Fig.~\ref{fig:ExactSpectral}(d) shows that the HOMO-LUMO gap grows for both increasing $\Delta v \gg U$ and $U \gg \Delta v$, whereas it takes the smallest values (without reaching zero) in the intermediate regime $\Delta v \sim U$. In what follows, gap errors $E_g - E_g^\text{Exact}$ in the $(\Delta v, U)$ plane are plotted as red/blue maps, while all other quantities are represented as orange/yellow/blue maps.

\section{Mean-field approaches}
\label{sec:mean-field}

In a mean-field approach, the interaction $U$ and the external potential $v$
in the Hamiltonian~\eqref{eq:Hamiltonian_Hubbard} are replaced by an effective potential $v^\text{eff}$, leading to a one-body Hamiltonian:
\beq
   \hat H^\text{eff} = -t\sum_{\sigma=\uparrow,\downarrow} (\hat{c}^\dagger_{1\sigma}\hat{c}_{2\sigma}+h.c) + \sum_{i=1}^2 v_i^\text{eff}\hat{n}_i.
\label{eq:Hamiltonian_meanfield}
\eeq
Its diagonalisation yields the two spin-degenerate eigenvalues:
\beq
\varepsilon^\text{eff}_\pm = \pm \frac{1}{2}\sqrt{(2t)^2+(\Delta v^\text{eff})^2} + \frac{v^\text{eff}_1+v^\text{eff}_2}{2}.
\label{eq:single_electron_eigenvalues}
\eeq
Moreover, as shown in Ref.\cite{Carrascal2015}, the site-occupation difference is obtained as (see also Appendix~\ref{app:exact}):
\beq
    \Delta n^\text{eff} =\frac{2\Delta v^\text{eff}}{\sqrt{4t^2 + (\Delta v^\text{eff})^2}} \,.
    \label{eq:N=1_Delta_n}
\eeq

Both the Hartree-Fock (HF) approximation \cite{Szabo1982}  and the Kohn-Sham (KS) scheme of density-functional theory \cite{Kohn1965} (DFT) formally belong to the class of mean-field approaches, where $v^\text{eff}$ is determined self-consistently with the diagonalisation of the Hamiltonian ~\eqref{eq:Hamiltonian_meanfield}.
In both cases, the effective-potential difference $\Delta v^\text{eff}<\Delta v$ encourages the two electrons to localize on different sites. 
In materials with long-range Coulomb interactions at play,  $v^\text{eff}$ is a local multiplicative potential in KS and a nonlocal integral operator in HF. 
Instead, in the Hubbard model with the on-site interaction $U$, the effective potentials share the same on-site form of Eq. ~\eqref{eq:Hamiltonian_meanfield} in KS and HF.
However, their underlying philosophies remain very different: while HF by definition neglects correlation, KS is an in principle exact mean-field approach for the electronic density, which in the Hubbard dimer yields $\Delta n ^\text{eff} = \Delta n$.

\subsection{Restricted Hartree-Fock approximation}\label{sec:HF}

The HF effective potential is $v_i^\text{RHF} = v_i + v^{\mathrm{H}}_i+v^{\mathrm{x}}_i$. In the restricted HF (RHF) formalism, it is spin-independent (the generalisation to unrestricted HF (UHF) is discussed in Sec.~\ref{sec:G0W0UHF}).
The Hartree potential $v^{\mathrm{H}}_i$ is the classical electrostatic potential generated by the electronic density, which in the Hubbard model is $v^{\mathrm{H}}_{i}=Un_i$. 
The Fock exchange potential  $v^{\mathrm{x}}_i$, which results from the antisymmetry of the many-electron wave function, instead reads $v_{i}^{\mathrm{x}}=-Un_i/2$. As a result, in the half-filled Hubbard dimer, the RHF effective-potential difference depends explicitly on the site occupation difference:
\beq
    \Delta v^\text{RHF} = \Delta v - U\frac{\Delta n}{2}.
    \label{eq:dvRHF}
\eeq
The RHF equation is thus solved self-consistently, in combination with Eq.~\eqref{eq:N=1_Delta_n} where $\Delta v^\text{eff} \to \Delta v^\text{RHF}$ (see Appendix~\ref{app:HF}).

\begin{figure}
 \centering
    \includegraphics[width=1.0\linewidth]{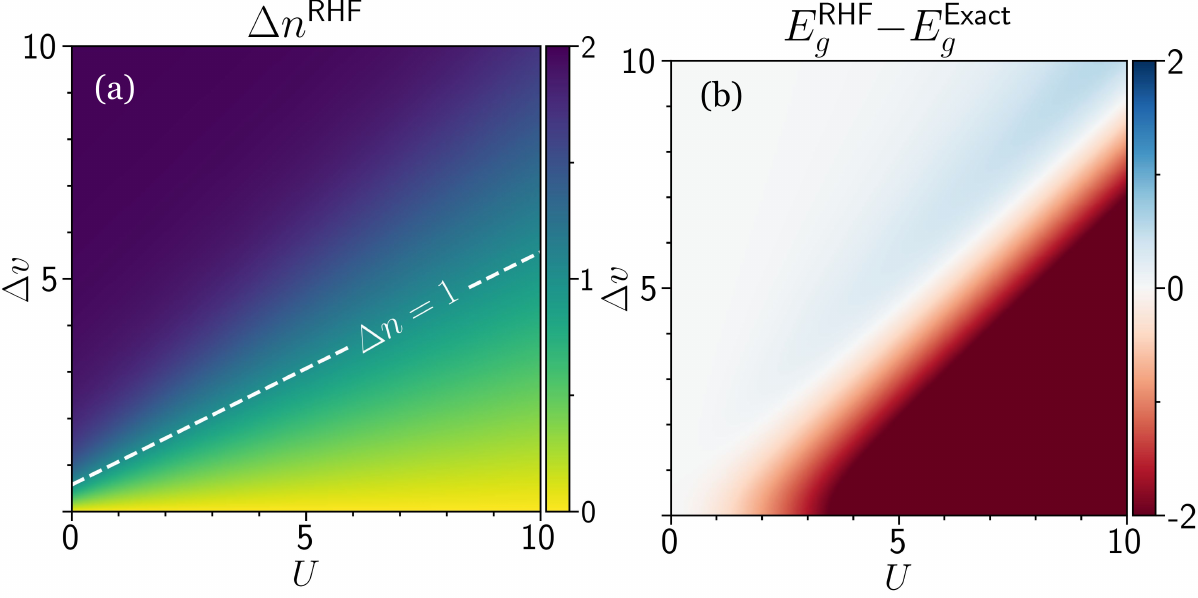}
    \caption{(a) Site occupation difference $\Delta n =n_1-n_2$ and (b) HOMO-LUMO gap error within the RHF approximation.}
    \label{fig:HF}
\end{figure}

The RHF approximation is capable to reproduce the effects of the interaction only partially, missing, by definition, correlation effects. In particular, the comparison of Fig.~\ref{fig:HF}(a)  and Fig.~\ref{fig:ExactSpectral}(b) shows that
$\Delta n^\text{RHF}$ is larger than the exact one: RHF underestimates the tendency of the Hubbard interaction towards favoring single site occupancies.
The HOMO-LUMO gap $E_g^{\rm RHF}$ is strongly underestimated in the Mott regime $U\gg\Delta v$ (see Fig.~\ref{fig:HF}(b)), where static mean-field schemes intrinsically fail.
Instead, the RHF error changes sign crossing the diagonal $\Delta v = U$, becoming a small overestimation, and tends to zero for $U \ll\Delta v$, where the effect of the interaction is negligible and  $\Delta v^\text{RHF}\to\Delta v$.
This behavior of the RHF gap error can be qualitatively understood as a consequence of the underestimation of interaction effects. Whereas the exact gap is the largest in the two limits $\Delta v \ll U$ and $\Delta v \gg U$ and the smallest for $\Delta v \sim U$ (see Fig.~\ref{fig:ExactSpectral}(d)), the RHF gap systematically "lags behind", alternating under- and overestimation of the gap, until it approaches the exact value for $\Delta v \gg U$. 

\subsection{Exact Kohn-Sham scheme}\label{sec:ExactKS}

In lattice models, density functionals are replaced by functions of the site occupations \cite{Carrascal2015,Capelle2013,Schoenhammer1995,Gunnarsson1986}.
In particular, in the half-filled Hubbard dimer, the key variable becomes the site-occupation difference $\Delta n$.
The KS effective potential is  $v^s_i = v_i + v^{\mathrm{H}}_i + v^{\mathrm{x}}_i + v^c_i$, where  the  difference with respect to the RHF effective potential $v^\text{RHF}_i$ is given by the correlation potential $v^c_i$.
In general, the xc potential is an unknown functional of the density and has to be approximated.
Here, the inversion of the KS equation allows for the determination of the exact KS potential difference $\Delta v^s$ that yields the target $\Delta n$. 
This amounts to inverting Eq.~\eqref{eq:N=1_Delta_n} and obtaining\cite{Carrascal2015}:
    \beq
    \Delta v^s = \frac{2t \Delta n}{\sqrt{4-\Delta n ^2}}. \label{eq:Delta_vs}
    \eeq
Moreover, the mean value of the KS potential $v^s$ is set by requiring that the occupied KS eigenvalue $\varepsilon^\text{s}_-$ (see Eq.~\eqref{eq:single_electron_eigenvalues} with $v^\text{eff}\to  v^s$) is equal to the exact HOMO (see Appendix~\ref{app:ExactKS}).

Fig.~\ref{fig:KS}(a) shows the resulting correlation potential difference $\Delta v^c$, which is always negative and corrects the overestimated $\Delta n^\text{RHF}$. $\Delta v^c$ is the largest in absolute value for $\Delta v \lesssim U$, where the RHF error on $\Delta n$ is also the largest.
We also note that for the symmetric dimer, where $\Delta v =0$,  even though $\Delta v^c = 0$ by symmetry, the on-site potentials $v_i^c$ still grow for increasing $U$.

The KS density $\Delta n$ is everywhere exact by construction.
Instead, the same exact KS scheme is not supposed to  also yield the exact HOMO-LUMO gap. The difference between the two values $E_g-E_g^{\rm KS}$ is the so called derivative discontinuity \cite{Perdew1982,Sham1983}.
Here, the difference arises entirely from the error on the LUMO energy and we find that the KS HOMO-LUMO gap is 
always smaller than the exact one (see Fig.~\ref{fig:KS}(b)),  as generally observed also in real materials  \cite{Carrascal2015,Kety2024} (see Appendix~\ref{app:ExactKS}).  In the low-interaction regime  $U \ll\Delta v$, similarly to RHF, $\Delta v^\text{s}\to\Delta v$ and the KS HOMO-LUMO gap tends to the exact one. Interestingly, the error remains small 
in the entire upper triangle where $U < \Delta v$.

\begin{figure}
    \centering
    \includegraphics[width=1.0\linewidth]{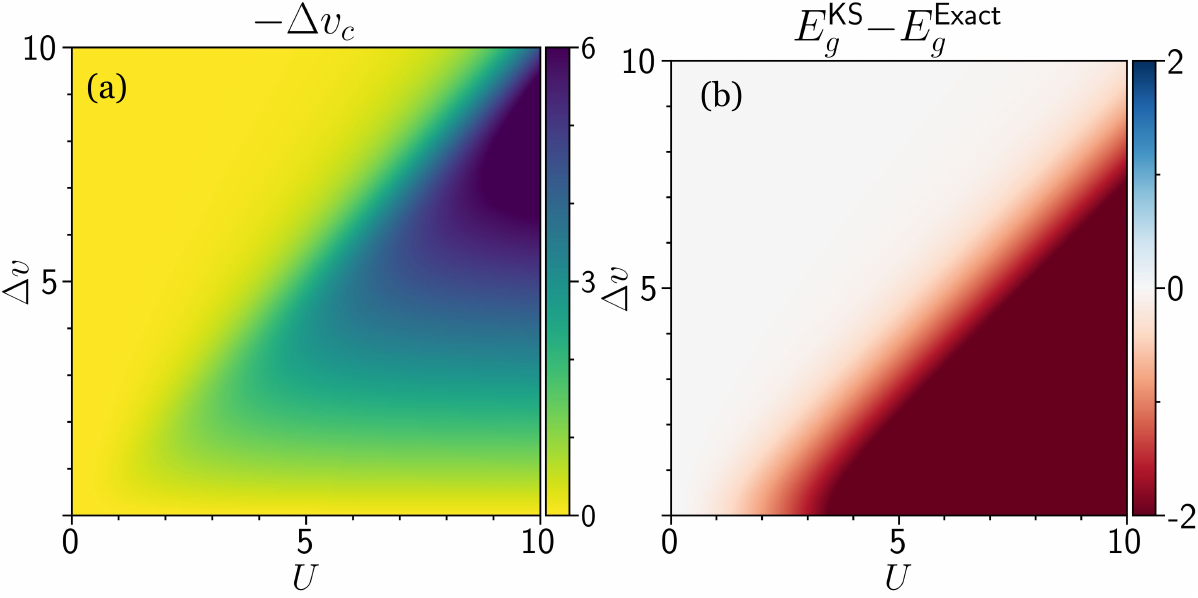}
    \caption{(a) Correlation potential difference $-\Delta v_c$ and (b) error on the HOMO-LUMO gap within the exact KS scheme.}
    \label{fig:KS}
\end{figure}

\subsection{Building a hybrid approximation} \label{sec:hybrid}

Hybrid functionals in DFT combine the local xc KS potential with the nonlocal Fock exchange potential of HF according to different mixing recipes  \cite{Becke1993,Becke1996,Perdew1996,Jaramillo2003,Heyd2006}. Hybrid functionals can be understood in the framework of a generalised KS scheme to yield, in principle, the exact ground-state density \cite{Garrick2020}. They are increasingly popular because they often provide  in practice  results  in better agreement with experiments, notably concerning the band gap.

In this spirit, one may ask whether there exists a  parameter $\alpha$ mixing KS and RHF exchange
\begin{align}
    v^{\mathrm{x}}_i(\alpha)& = \alpha v^{\mathrm{x, RHF}}_i + (1-\alpha)v^{\mathrm{x, KS}}_i \\
     & = -\alpha U \frac{n_i^\text{RHF}}{2} -(1-\alpha) U \frac{n_i}{2}
    \label{eq:hybrid}
\end{align}
such that the resulting effective potential $v_i + v^{\mathrm{H}}_i + v^\mathrm{x}_i(\alpha) + v^c_i$
gives the exact HOMO-LUMO gap in the Hubbard dimer.
Here the RHF and exact KS  site occupations are used as inputs, which means that the
hybrid effective potential here is not used self-consistently (contrary to the common use of hybrid functionals in materials).
Therefore, a mixing parameter $\alpha=0$ corresponds to the exact KS scheme, while $\alpha=1$ corresponds to using the RHF exchange in the KS effective potential.
Such a hybrid potential could be particularly useful in the regime where the RHF HOMO-LUMO gap is overestimated while is  underestimated within the KS scheme.

\begin{figure}
 \centering
    \includegraphics[width=1.0\linewidth]{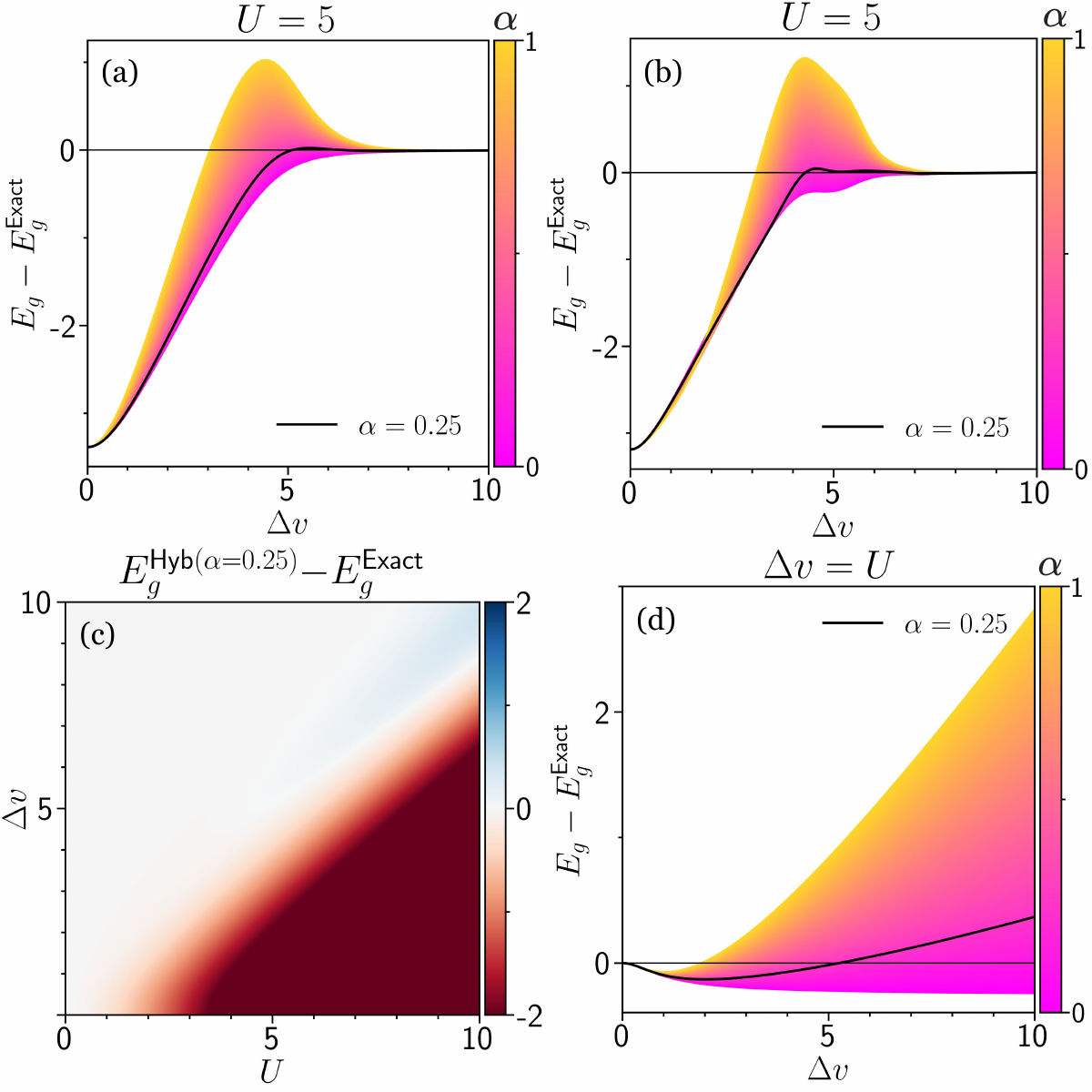}
    \caption{(a) Hybrid KS HOMO-LUMO gap error for $U=5$, in the asymmetric dimer and (b) in the asymmetric tetramer for different values of the $\alpha$ parameter (see color scales), as a function of $\Delta v$. The black line highlights the performance of the choice $\alpha=0.25$. (c) Hybrid KS HOMO-LUMO gap error for $\alpha=0.25$ in the dimer. (d)  Hybrid KS HOMO-LUMO gap error for $\Delta v = U$ in the dimer for different values of the $\alpha$ parameter.}
    \label{fig:HybridKS}
\end{figure}

Fig.~\ref{fig:HybridKS}(a) displays, for each $0 \le \alpha \le 1$, the resulting HOMO-LUMO gap errors as a function of $\Delta v$ for the representative case $U=5$. Notably, the value $\alpha=0.25$ that minimizes the error for $\Delta v \le U$ in the dimer is optimal also in the Hubbard tetramer in the same regime,  see Fig.~\ref{fig:HybridKS}(b). This indicates a good level of transferability of the mixing parameter $\alpha$.
However, the same $\alpha=0.25$ still underestimates the gap in the regime $U \gg \Delta v$ (see Fig.~\ref{fig:HybridKS}(c)), where both KS and RHF perform badly (see Figs.~\ref{fig:HF} and~\ref{fig:KS}). Indeed, in the limit $U/\Delta v \to \infty$ the mean-field gap does not depend on the effective potential $v^{\rm eff}$  but only on $t$. This suggests that an effective hopping term could therefore cure the gap error in the Mott regime.
In particular, along the $\Delta v = U$ cut, the gap is increasingly overestimated as $\Delta v = U$ grows, and this systematic error cannot be remedied by adjusting $\alpha$ (see Fig.~\ref{fig:HybridKS}(d)). 

In summary, consistently with what is observed in real materials\cite{Jaramillo2003,Maier2019,Marques2011,Skone2014,Gerosa2018}, there is no single value of $\alpha$ that is able to minimize the HOMO-LUMO gap error in the whole $(\Delta v, U)$ parameter range, remedying the shortcomings of the RHF approximation and KS scheme. This motivates shifting our attention to approximations of the one-body Green's function $G_{ii}(\w)$, which is in principle designed to provide the correct HOMO-LUMO gaps.

\section{$G_0W_0$ approximation and beyond}
\label{sec:gw}

Without the knowledge of the ground-state many-body wave function, the one-body Green's function $G(\w)$ (whence the spectral function $\mathcal{A}(\omega)$)  can be alternatively obtained, in principle exactly, as the solution of the Dyson equation \cite{Martin2016}:
\beq
    G(\omega) = \left[G_0^{-1}(\omega) -(\Sigma^{\mathrm{xc}}(\omega) - v^{\mathrm{xc}})\right]^{-1},
    \label{eq:Dyson1GF}
\eeq
where $G_0(\omega)=(\w-\hat H^\text{eff})^{-1}$ is the resolvent  of the effective mean-field Hamiltonian~\eqref{eq:Hamiltonian_meanfield}, $\Sigma^{\mathrm{xc}}(\w) \equiv \Sigma^{\mathrm{x}} + \Sigma^{c}(\w)$ is the dynamical exchange correlation self-energy encoding many-body xc effects, and $v^{\mathrm{xc}}$ is the xc contribution to the effective potential $v^\text{eff}$. Eq.~\eqref{eq:Dyson1GF}  can be written in the basis of the mean-field orbitals $\ket{\alpha}$ and has to be understood as a matrix equation. However, instead of solving the full Dyson equation~\eqref{eq:Dyson1GF}, it is often assumed that $\Sigma^{\mathrm{xc}}(\w)$ is diagonal in the basis  $\ket{\alpha}$, so that the spectral function can be obtained as:
\beq
\mathcal{A}_{\alpha\alpha}(\omega) = \frac{1}{\pi} \frac
{|\text{Im} \Sigma^{\mathrm{xc}}_{\alpha\alpha}(\omega)|}
{(\w-\varepsilon_\alpha - (\text{Re} \Sigma^{\mathrm{xc}}_{\alpha\alpha}(\omega) -  v^{\mathrm{xc}}_{\alpha})^2 + (\text{Im} \Sigma^{\mathrm{xc}}_{\alpha\alpha}(\omega))^2}.
\label{eq:Spectral_diagonal_approximation}
\eeq
If $|\text{Im} \Sigma^{\mathrm{xc}}|$ is not too large, the  QP energies can be calculated as: 
\beq
    \varepsilon_\alpha^\text{QP} = \varepsilon_\alpha +
    Z_\alpha \left( \text{Re}\Sigma^{\mathrm{xc}}_{\alpha\alpha}(\varepsilon_\alpha) -  v^{\mathrm{xc}}_{\alpha}\right)
    \label{eq:QPA}
\eeq
where the renormalization factor for the state $\alpha$ is
\beq
    Z_\alpha = \left( 1-\frac{\partial  \text{Re}\Sigma^{\mathrm{xc}}_{\alpha\alpha}(\w)}
    {\partial \omega}\bigg|_{\varepsilon_\alpha} \right)^{-1}.
    \label{eq:Z_QPA}
\eeq
The difference between the linearized scheme~\eqref{eq:QPA} and the solution of Eq.~\eqref{eq:Dyson1GF} can be quite significant (see Appendix~\ref{app:QPA}).
We also note that in the Hubbard model $\Sigma^{\mathrm{x}}=v^{\mathrm{x}}$: the exchange terms cancel out in Eqs.~\eqref{eq:Dyson1GF}-\eqref{eq:QPA}.

In this framework, approximations to  $G(\omega)$ can be directly expressed in terms of approximations to $\Sigma^{\mathrm{xc}}(\w)$. 
In principle, $\Sigma^{\mathrm{xc}}$ is a functional of  $G$, which would make the scheme self consistent.
In practice, self consistency is generally avoided: the QP energies~\eqref{eq:QPA} are calculated as  first-order corrections with respect to the mean-field starting point.

In the popular Hedin's $GW$ approximation
\cite{Hedin1965}, the self-energy is approximated as a product of the Green's function $G$ and the screened interaction $W$
\beq
    \Sigma^{\mathrm{xc},GW} = iGW,
    \label{eq:GW_self}
\eeq
where the screened interaction in the Hubbard model takes the form
\beq 
W = U + U P W. \label{eq:W}
\eeq
In the standard $GW$ approximation, $W$ is approximated within the random-phase approximation (RPA), $W \approx W^{\rm RPA}$, which corresponds to setting the irreducible polarizability $P$ equal to the product of two Green's functions: 
\beq
P^{\text{RPA}}=-iG G.
 \label{eq:RPA}
\eeq
The $GW$ approximation neglects the so called vertex function\cite{Hedin1965} and can be viewed as a first-order expansion of the self-energy in terms of $W$ \cite{Hedin1965}. To keep the analysis manageable, here we don't consider second-order contributions and we refer to the pertinent literature \cite{ElSahili2026,Bruneval2024,Foerster2022,Wang2021,Ren2015,Grueneis2014,Shirley1996,Bobbert1994}.

The crucial physical phenomenon beyond the HF approximation that is captured by the $GW$ approximation is the dynamical screening of the interaction.
The $GW$ self-energy~\eqref{eq:GW_self} can be understood in terms of an electron-boson coupling picture, where the coupling is between
a charged quasiparticle (an additional hole or electron) and the  electron-hole pairs that give rise to its dynamical screening.
Explicitly, the correlation contribution to the $GW$ self-energy ~\eqref{eq:GW_self}  can be written as \cite{Hedin1999}:
\beq
    \begin{split}
        \Sigma_{ij}^{c,GW}(\omega)&=
        \sum_h\sum_t \frac{S_{ij,th}}{\omega-(\varepsilon_h-\Omega_t)-i\eta} \\
        & + \sum_e \sum_t \frac{S_{ij,te}}{\omega-(\varepsilon_e+\Omega_t)+i\eta}
    \end{split}
    \label{eq:GW_self_schematic}
\eeq
where $\Omega_t$ are the neutral electron-hole transitions, $\varepsilon_{h/e}$ the energies of the  occupied (hole) or empty (electron) states,  $S_{ij,te}$ and $S_{ij,th}$  give the amplitudes of the electron-boson coupling, and $\eta \to 0^+$ is a positive infinitesimal (see Appendix~\ref{app:G0W0_self} for details).
Eq.~\eqref{eq:GW_self_schematic} shows that the correlation contribution to the $GW$ self-energy results from the sum of two terms deriving from the coupling with occupied and empty states, respectively:  $\Sigma^{c,GW}=
\Sigma^{c,h}+\Sigma^{c,e}$.

In the following, in Sec.~\ref{sec:startingg0w0}
we will benchmark and analyse the  HOMO-LUMO gaps obtained in the perturbative scheme~\eqref{eq:QPA}
where $G$ is replaced by $G_0$ in Eqs.~\eqref{eq:GW_self} and~\eqref{eq:RPA}, leading to the replacement of $W^{\rm RPA}$ by the one-shot RPA screening $W_0$.
This represents the standard one-shot $G_0W_0$ approach that significantly improves QP energies in a wide range of solids and molecules \cite{Strinati1980,Hybertsen1986,Schilfgaarde2006,Bruneval2013,Golze2019}.
We will compare different effective Hamiltonians, with the corresponding eigenstates $\ket{\alpha}$ and eigenvalues  $\varepsilon_\alpha$, which are used as zero-order ingredients in Eq.~\eqref{eq:QPA} and for the construction of $G_0$ and $W_0$.
Finally, in Sec.~\ref{sec:beyondWPRA} we will investigate the impact of different approximations of the screening beyond the RPA.

\subsection{Starting-point dependence in the $G_0W_0$ scheme}
\label{sec:startingg0w0}

\subsubsection{Exact Kohn-Sham and Restricted Hartree-Fock}

\begin{figure}
 \centering
    \includegraphics[width=1.0\linewidth]{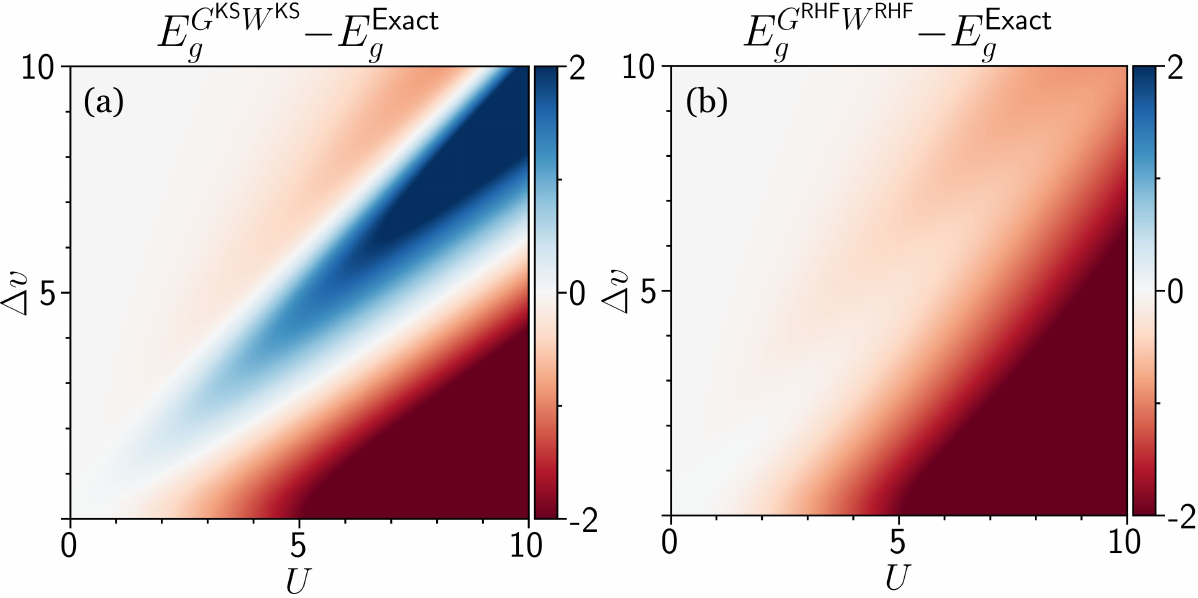}
    \caption{HOMO-LUMO gap error within the $G_0W_0$ approximation, using (a) KS and (b) RHF starting points.} 
  \label{fig:G0W0_KSvsRHF_dimer}
\end{figure}

Fig.~\ref{fig:G0W0_KSvsRHF_dimer} shows the  HOMO-LUMO gap errors in the Hubbard dimer within the $G_0W_0$ approximation using the RHF (left panel) and the exact KS (right panel) mean-field starting points in Eq.~\eqref{eq:QPA}, respectively. 
As expected for a first-order perturbative scheme, the quality of the results depends on the choice of the zero order. This is consistent with the analogous comparison \cite{DiSabatino2021} in the symmetric dimer between the RHF and the non-interacting Green's function.
However, more surprisingly, the $G_0W_0$ gaps are generally of comparable quality, or even (much) worse, than both the KS and RHF results (compare Fig.~\ref{fig:G0W0_KSvsRHF_dimer} with Fig.~\ref{fig:HF}(b) and Fig.~\ref{fig:KS}(b)). A notable exception is  the symmetric limit $\Delta v \ll U$, where the $G_0W_0$ correction successfully opens the gap, as  found also in Ref. \cite{Orlando2023}.

In particular, in the strongly-interacting regime $U \gg \Delta v$, the  $G_0W_0$ gaps  remain underestimated. Instead, around the diagonal $\Delta v = U$,  $G_0W_0$ overshoots the corrections relative to both starting points.  
In particular, the small overestimation of the RHF gap becomes an underestimation, while the systematic underestimation of the KS gap is turned into a large overestimation, which grows for increasing  $\Delta v$ in the $\Delta v = U$ regime.
Overall, $G_0W_0$ performs better when based on the RHF starting point than on the KS one, even though KS gives the exact occupations $\Delta n$ and the exact HOMO. This behavior is specific to the Hubbard dimer, whereas in the tetramer the trend is reversed (see Appendix~\ref{app:G0W0tetramer}). This finding is in line with the expectation that the HF approximation becomes less accurate in extended systems where screening effects dominate.

\begin{figure}
 \centering
    \includegraphics[width=1.0\linewidth]{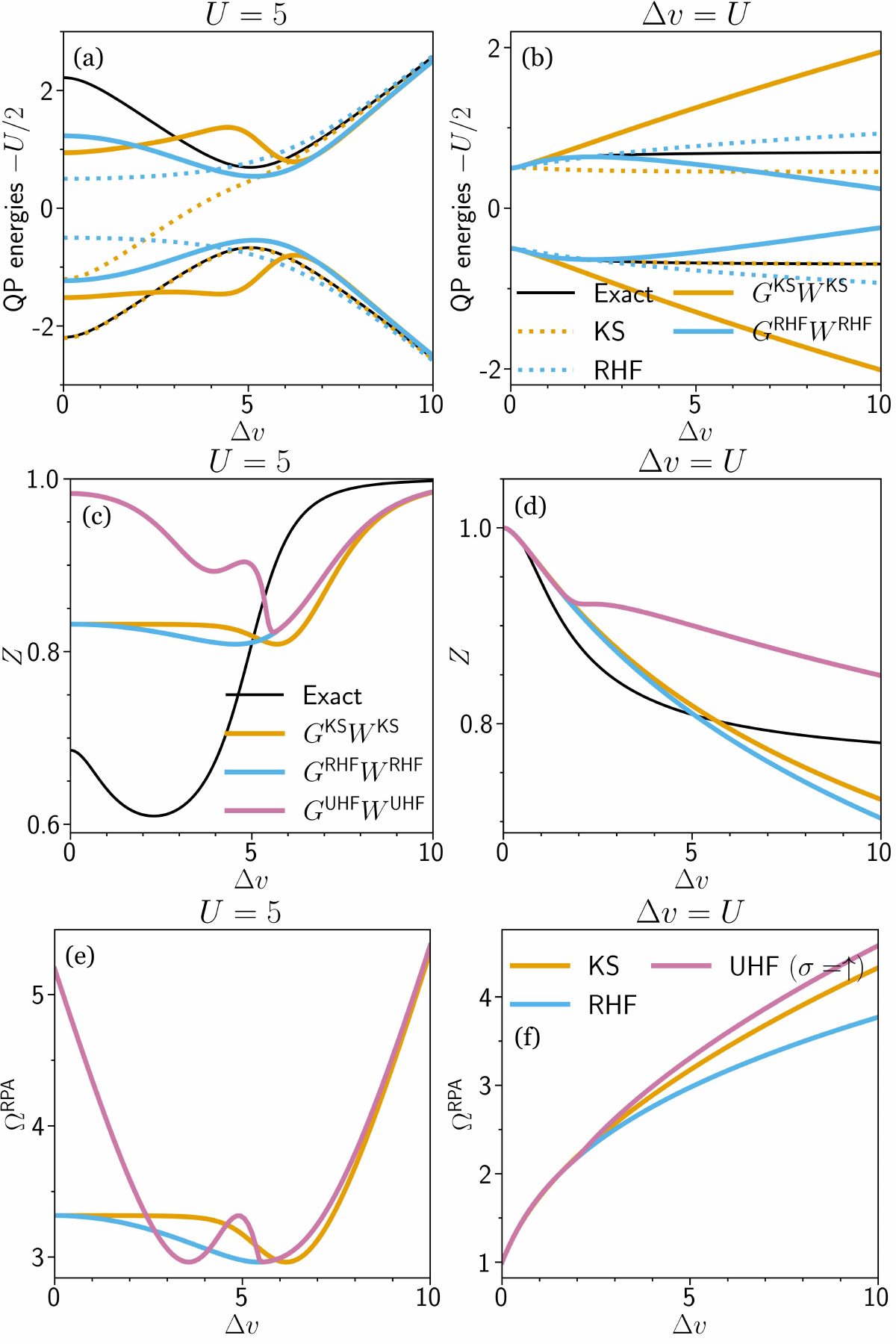}
    \caption{(a)-(b) HOMO and LUMO energies, (c)-(d) renormalization factors $Z$, and (e)-(f) transition energy $\Omega_t$, which correspond to the pole of $W_0(\w)$, calculated  within the $G_0W_0$ approximation in the Hubbard dimer for KS, RHF and UHF starting points, for (left column) the $U=5$  and (right column) $\Delta v = U$ (right) cuts. We note that the KS HOMO is exact by construction. Moreover, UHF coincides with RHF for $\Delta v \gg U$ (see Sec.~\ref{sec:G0W0UHF}).}
    \label{fig:G0W0_KSvsRHF_dimer_1D}
\end{figure}

To understand the performance of $G_0W_0$ more in detail, we analyse the corrections to the HOMO and LUMO energies from Eq.~\eqref{eq:QPA} separately.
Fig.~\ref{fig:G0W0_KSvsRHF_dimer_1D} displays the results  as a function of $\Delta v$ for two cuts across the $(\Delta v, U)$ plane: the vertical cut $U=5$ (left panels) and the diagonal $\Delta v = U$ (right panels).
The comparison of solid and dotted lines for QP energies in
Fig.~\ref{fig:G0W0_KSvsRHF_dimer_1D}(a)(b) shows that $G_0W_0$ corrections starting from RHF
have the same size but opposite signs for HOMO and LUMO, respectively (see Appendix~\ref{app:absolute_energy_GW}).
Adopting the exact KS as a starting point, instead, $G_0W_0$ upshifts the HOMO and downshifts the LUMO, except for the regime $\Delta v \simeq U$, where the sign of the errors is reversed for both the HOMO and the LUMO, resulting in an overestimation of the gap.

The $G_0W_0$ renormalization factor $Z$, which remains the same for HOMO and LUMO, is quite similar for the two starting points (see Fig.~\ref{fig:G0W0_KSvsRHF_dimer_1D}(c)(d)). It is globally higher than the exact values, which means that $G_0W_0$ underestimates dynamical correlations, except for $\Delta v \sim U$. In particular, in the limit $\Delta v = U \to \infty$ the $G_0W_0$ $Z$ factor tends to zero, while the exact $Z$ asymptotically goes to $\sim 0.8$ (see Fig.~\ref{fig:ExactSpectral}(d)).

Since the  $G_0W_0$ renormalization factors $Z$ are similar in the two cases, the main difference between the $G_0W_0$ corrections from  the KS and RHF starting points must originate from the self-energy matrix element in Eq.~\eqref{eq:QPA}.
The hole and electron terms of the correlation self-energy (see Eq.~\eqref{eq:GW_self_schematic} and Appendix~\ref{app:G0W0_self}) for the HOMO matrix element ($\ket{\alpha}=\ket{-}$) in the Hubbard dimer explicitly read:
\begin{equation}
\begin{split}
    \Sigma_{\alpha\alpha}^{c,h}(\varepsilon^\text{eff}_\alpha) = & \frac{A^\text{RPA} U^2}{\Omega^\text{RPA}}\left(\frac{\Delta n^\text{eff}}{2}\right)^2 \\
    \Sigma_{\alpha\alpha}^{c,e}(\varepsilon^\text{eff}_\alpha) = & \frac{A^\text{RPA} U^2}{E_g^\text{eff}+\Omega^\text{RPA}}\left( \left(\frac{\Delta n^\text{eff}}{2}\right)^2 -1 \right)
\label{eq:expval_Sigma_G0W0}
\end{split}
\end{equation}
where $\Omega^\text{RPA}$ and $A^\text{RPA}$ are the neutral transition energy corresponding to the  pole of $W_0(\w)$ and its amplitude, respectively, and $\Delta n^\text{eff}$ is the starting point occupation difference. 
For the LUMO, the hole and electron contributions are switched compared to Eq.~\eqref{eq:expval_Sigma_G0W0} and get a minus sign.

\begin{figure}
 \centering
    \includegraphics[width=1.0\linewidth]{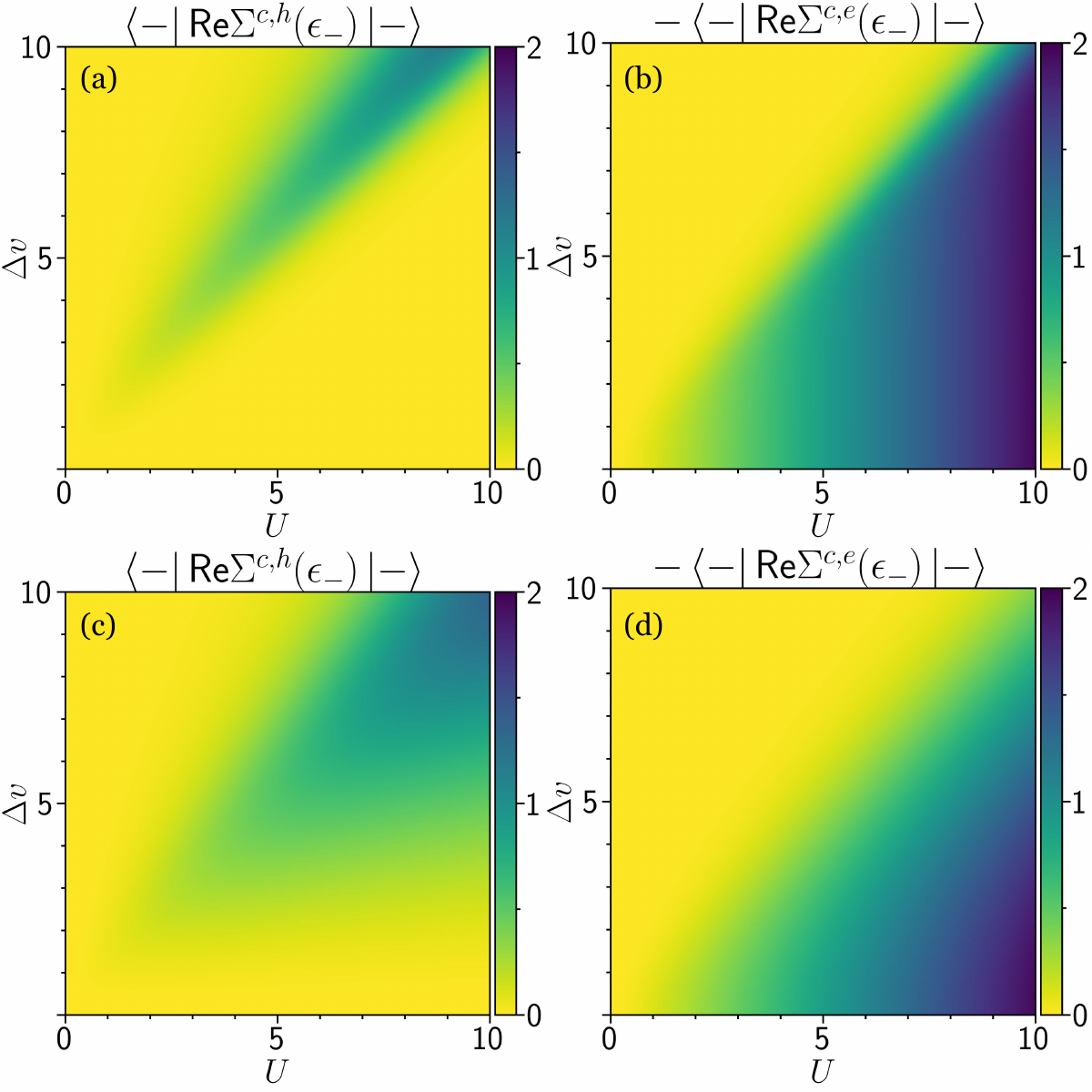}
    \caption{Contributions of (a)(c) $\Sigma^{c,h}$ and (b)(d) $-\Sigma^{c,e}$ for the $G_0W_0$ HOMO correction to (a)(b) the KS  and (c)(d) RHF  starting points.}
  \label{fig:2D_eh_contributions_G0W0}
\end{figure}

Remarkably, we find that  both terms can be written as explicit functions of the site-occupation differences, whereas in general the self-energy is an unknown functional of the density\cite{Sham1966}.
The two terms are displayed in Fig.~\ref{fig:2D_eh_contributions_G0W0} using KS or RHF ingredients, (see top or bottom panels, respectively).
$\Sigma^{c,e}$ is always negative since $\Delta n^{\rm eff} 
\leq 2$. In contrast, $\Sigma^{c,h}$ is always positive.
While the positive contribution of $\Sigma^{c,h}$ to the HOMO helps correcting the gap overestimation in RHF for $\Delta v \sim U$, it further deteriorates the KS gap, which is already underestimated. Moreover, the negative contribution of $\Sigma^{c,e}$ helps opening the mean-field gaps in the regime of large interaction where $\Delta n^\text{eff} \to 0$. However, the effect is larger for the RHF starting point since  $\Sigma^{c,e}$ is proportional to $(\Delta n^{\rm eff}/2)^2-1$
and $\Delta n < \Delta n^{\rm RHF}$.  

For the KS starting point, Figs.~\ref{fig:2D_eh_contributions_G0W0}(a)(b) reveal a transition from a dominant contribution of $\Sigma^{c,h}$  at large $\Delta v/U$ to a dominant contribution of $\Sigma^{c,e}$ at small $\Delta v/U$  (vice-versa for the LUMO). The transition takes place for $\Delta v $ slightly larger than $U$, where the sum of the two contributions vanishes. 
The same overall behavior of $\Sigma^{c,h}$ and $\Sigma^{c,e}$ is found with the RHF starting point (see Figs.~\ref{fig:2D_eh_contributions_G0W0}(c)(d)). However, the transition between the two regimes is smoother, leading to an overlap between $\Sigma^{c,h}$ and $\Sigma^{c,e}$, and takes place at lower $\Delta v /U$ ratio. Therefore, the main difference between the two starting points is  found along the diagonal.

In Eq.~\eqref{eq:expval_Sigma_G0W0} both the mean-field gap $E_g^\text{eff}$ and the transition energy $\Omega^\text{RPA}$ (see Fig.~\ref{fig:G0W0_KSvsRHF_dimer_1D}(e)(f)) are similar using either KS or RHF eigenvalues.
Since also the amplitude $A^\text{RPA}$ turns out to be similar\footnote{Interestingly, when the screened interaction $W_0$ is constructed from either the KS or RHF reference, the resulting $G_0W_0$ gap remains unchanged for both starting points.} (see Appendix~\ref{app:G0W0_self}), 
we conclude that the difference between the two $G_0W_0$ correlation self-energies originates mainly from the different occupation differences $\Delta n^\text{eff}$. In particular, for the KS starting point, the strong variation as a function of $\Delta v / U$ of the exact occupation difference $\Delta n$ when $\Delta v \sim U$
is responsible for the abrupt behavior of the correlation self-energy in this regime. Instead, the much smoother behavior of the RHF occupation difference explains the smoothness of the self-energy in the lowest panels of Fig.~\ref{fig:2D_eh_contributions_G0W0}, and thus in the $G_0W_0$ gap correction.

For $\Delta v = U$, for the RHF starting point, the correlation self-energy $\Sigma^{c,h}+\Sigma^{c,e}$  is positive for the HOMO and negative for the LUMO resulting into a  gap closing that becomes more pronounced for growing  $\Delta v = U$. 
In contrast, for the KS case, the correlation self-energy $\Sigma^{c,h}+\Sigma^{c,e}$   is negative for the HOMO and positive for the LUMO, giving rise to a gap opening that increases with growing  $\Delta v = U$.
This behavior of the self-energy arises entirely from the $U$ dependence of the term $A^\text{RPA}U^2/\Omega^\text{RPA}$. Indeed, in KS both  $\Delta n=1$ and the gap $E_g^\text{KS}$ remain constant for all  $\Delta v = U$ (see Figs.~\ref{fig:ExactSpectral}(b) and~\ref{fig:G0W0_KSvsRHF_dimer_1D}(b)).
In addition, the subtraction of the KS correlation potential $v^c$ in Eq.~\eqref{eq:QPA} also significantly enhances the gap opening for $\Delta v \sim U$, explaining the bad performance of the $G_0W_0$ approximation.

This analysis highlights the crucial role of starting-point occupation differences $\Delta n^{\rm eff}$ in the $G_0W_0$ calculations for the Hubbard dimer. Remarkably, using the exact occupations as input to the self-energy can actually worsen the results. This suggests that the performance of the $G_0W_0$ self-energy relies on a subtle balance of error cancellations.

\subsubsection{Hybrid Kohn-Sham scheme}

The results obtained within $G_0W_0$ approximation using 
the hybrid KS scheme as a starting point  confirm these conclusions.

\begin{figure}
 \centering
    \includegraphics[width=1.0\linewidth]{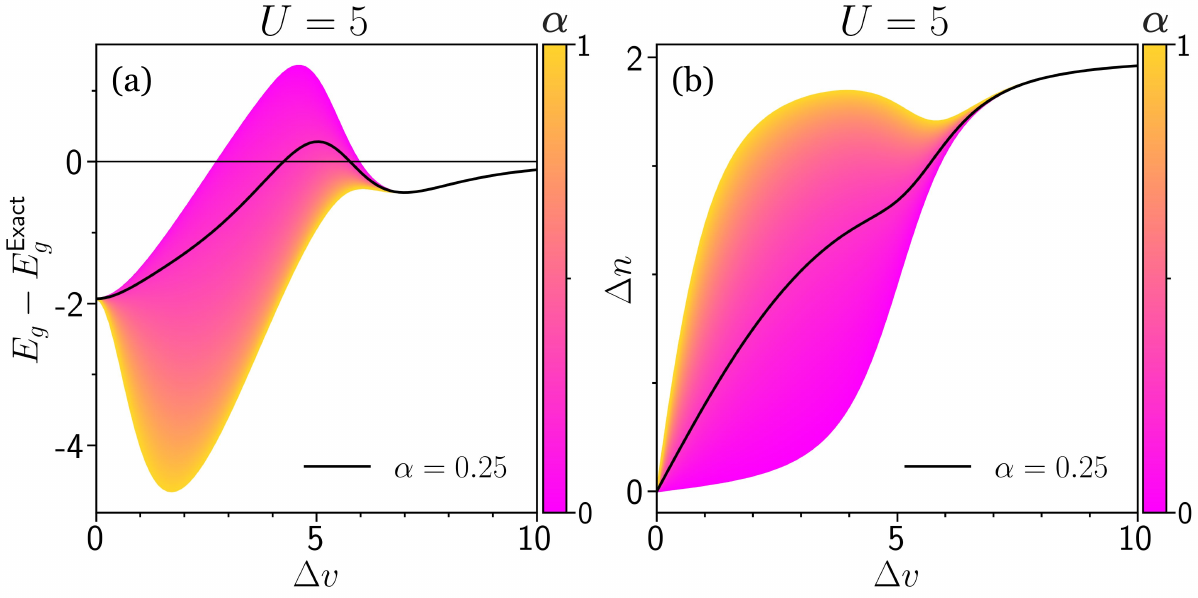}
    \caption{(a) HOMO-LUMO gap error within the $G_0W_0$ approximation with the hybrid KS starting point and (b)  the occupation difference $\Delta n$ of the corresponding hybrid KS scheme, for different values of the mixing parameter $\alpha$ (see color scale), as a function of $\Delta v$ for  $U=5$. The black line highlights the performance of the choice $\alpha=0.25$.}
    \label{fig:HybridKS_GW}
\end{figure}

In the Hubbard dimer, the hybrid KS gap (see Fig.~\ref{fig:HybridKS}(a)) is independent from $\alpha$ in the limits $\Delta v \rightarrow 0$, where the KS and HF energies depend only weakly on the effective potential (see also Eq.~\eqref{eq:single_electron_eigenvalues}).
In contrast, the error of the $G_0W_0$ gap calculated starting from the same hybrid KS depends strikingly  on $\alpha$ for all $\Delta v \lesssim U$, and in particular at small $\Delta v$ (see Fig.~\ref{fig:HybridKS_GW}(a)).

As for the KS hybrid gap itself, we can search for the value of $\alpha$ that minimizes the $G_0W_0$ gap error at fixed $U$ (see Fig.~\ref{fig:HybridKS_GW}(a)). In this case, $\alpha \sim 0.25$ turns to be a good compromise over the whole $U=5$ cut, and particularly near $\Delta v = U$, as for the KS hybrid gap (see Sec.~\ref{sec:hybrid}).
Since the quadratic dependence of the $GW$ correction on the site-occupation difference (Eq.~\eqref{eq:expval_Sigma_G0W0}) holds also for the hybrid KS scheme, the relative success of hybrid starting points is explained by the smoother transition between single and double occupancy for intermediate values of $\alpha$ compared to the exact density (see Fig.~\ref{fig:HybridKS_GW}(b)).

However, as for the hybrid KS gap, the good performance of a single value of $\alpha$ is not transferable to different interaction strengths.
Interestingly, the mixing parameter $\alpha=0.25$ that leads to the  best $G_0W_0$ gap for $U=5$ at the same time gives a site-occupation difference $\Delta n$ that is half way between the exact KS ($\alpha=0$) and the $\alpha=1$ result (see Fig.~\ref{fig:HybridKS_GW}(b)).

\subsubsection{Beyond the perturbative $G_0W_0$ scheme}

\begin{figure}
 \centering
    \includegraphics[width=1.0\linewidth]{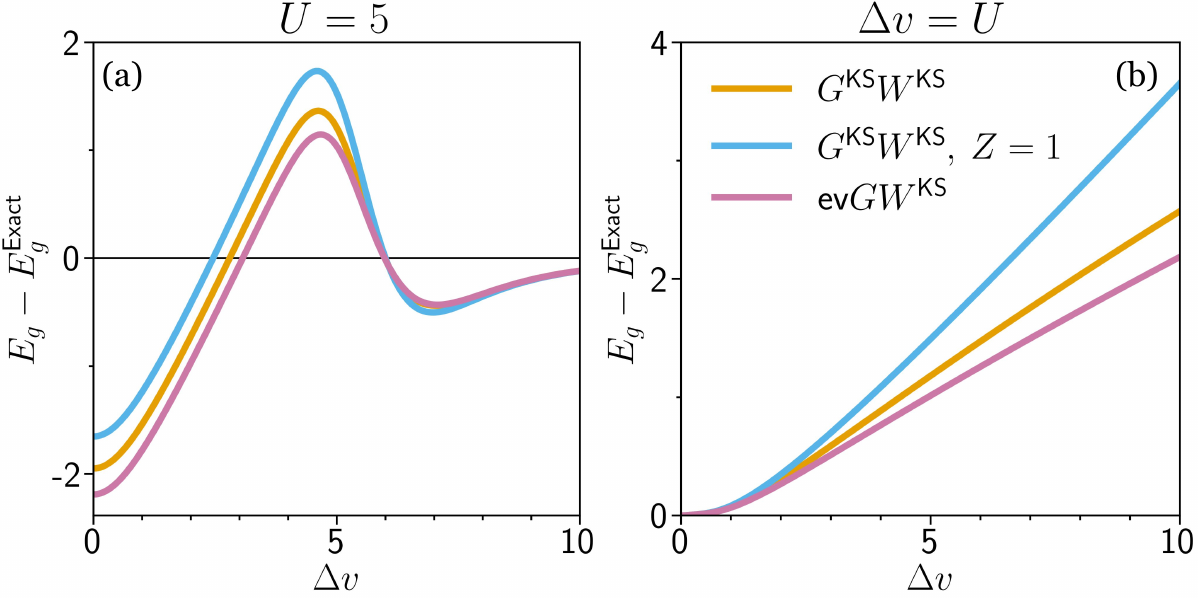}
    \caption{HOMO-LUMO gap error as a function of $\Delta v$ for (a) $U=5$ and (b) $U=\Delta v$. Three flavors are compared: $G_0W_0$, $G_0W_0$ with $Z=1$, and ev$GW_0$, for the KS starting point.}
    \label{fig:evGW_KS_1D}
\end{figure}

The analysis carried out in the last sections indicates a strong dependence on the starting point of the $G_0W_0$ results for the gap.
The simplest computational scheme that goes beyond the one-shot $G_0W_0$ scheme is the energy-only self-consistent $GW$ approach\cite{Northrup1987,Shishkin2007,Bruneval2014} (termed ev$GW_0$ here), where the quasiparticle energies are updated iteratively in the poles of $G$, leaving both the starting point wavefunctions and $W_0$ unchanged.
We find however that ev$GW_0$ shows little difference compared to $G_0W_0$ in the Hubbard dimer when starting from the exact KS (see Fig.~\ref{fig:evGW_KS_1D}). 
The ev$GW$ results where quasiparticle energies are updated both in the Green's function and the screened interaction is similar to  ev$GW_0$ as well.

It has been argued that enforcing $Z=1$ in a $G_0W_0$ calculation effectively mimics eigenvalue self-consistency \cite{Niquet2004,vanSchilfgaarde2006}. However, Fig.~\ref{fig:evGW_KS_1D} demonstrates that this is not the case for the Hubbard dimer: the $Z=1$ $G_0W_0$ gap differs from the ev$GW_0$ result and is in fact the least accurate.

\subsubsection{Unrestricted Hartree-Fock}
\label{sec:G0W0UHF}

\begin{figure}
 \centering
    \includegraphics[width=1.0\linewidth]{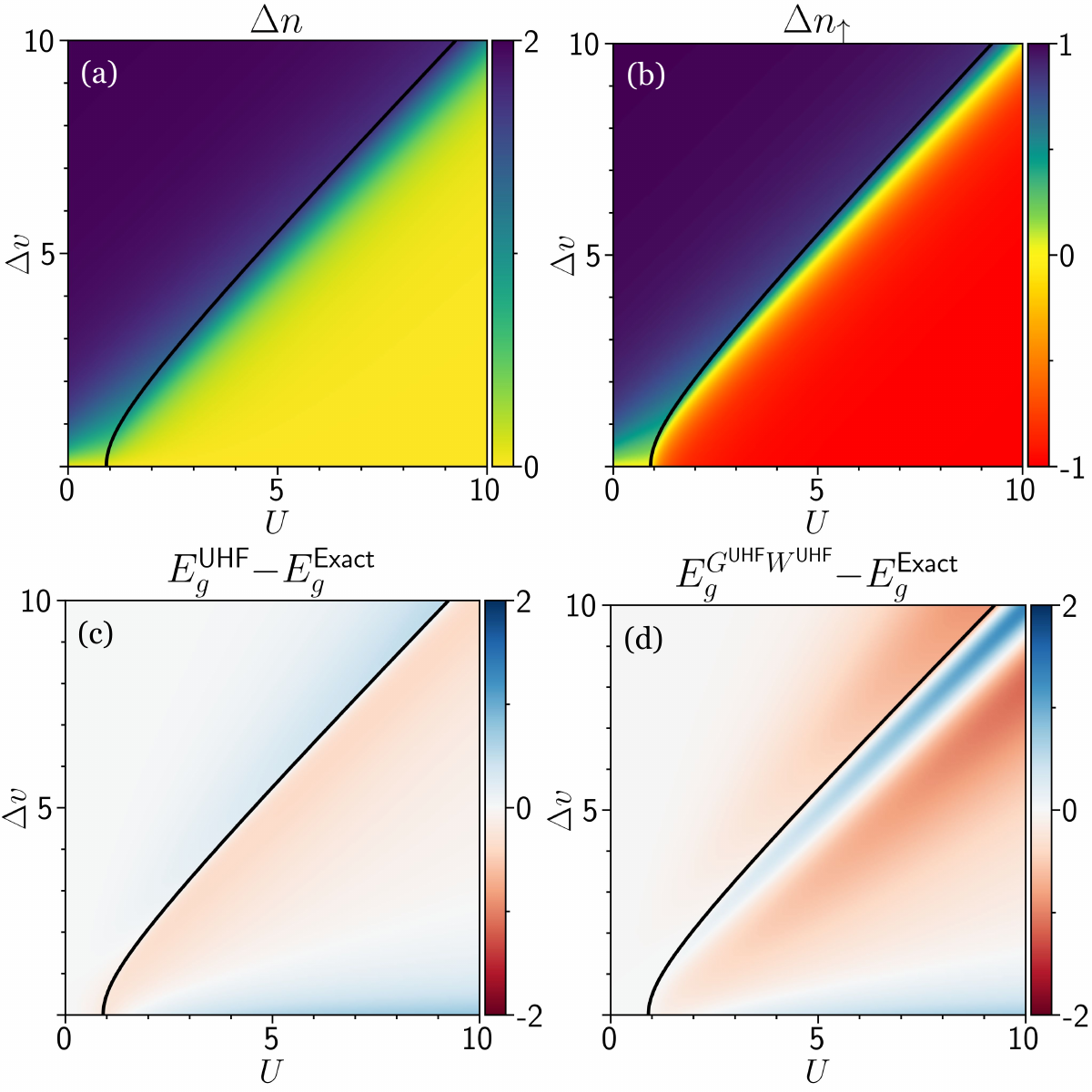}
    \caption{(a) UHF  site-occupation difference, and (b) spin-up site-occupation difference. HOMO-LUMO gap error (c) within the UHF approximation and (d) the $G_0W_0$ approximation with UHF starting point. The solid line indicates the transition between the spin-polarized (small $\Delta v/U$) and spin-unpolarized (large $\Delta v/U$) ground-states.
    }
    \label{fig:UHF}
\end{figure}

In the unrestricted Hartree-Fock (UHF) approach, the single-particle orbitals can be different for the spins ${\sigma=\uparrow,\downarrow}$, giving rise to a spin-dependent effective potential $v^\text{eff}_{i,\sigma}$.
In the Hubbard dimer, the UHF solution converges to the paramagnetic RHF solution for $\Delta v \gtrsim U$, while an antiferromagnetic ground-state is found for $\Delta v \lesssim U$ (see e.g. Refs. \onlinecite{Carrascal2015,Ullrich2018}).
The UHF approximation gives a  much better description of the site occupations $n_i=n_{i,\uparrow}+n_{i,\downarrow}$ (see Fig.~\ref{fig:UHF}(a)) and of the HOMO-LUMO
gap (see Fig.~\ref{fig:UHF}(c)) than the RHF approximation, although at the price of a fictitious magnetization (see Appendix~\ref{app:HF}). 
Contrary to the spin-restricted case, $\Delta v^\text{eff}_\sigma$ does not go to zero  in the $\Delta v\to 0$ limit, which allows the gap to be larger than $2t$ in Eq.~\eqref{eq:single_electron_eigenvalues}.
The HOMO-LUMO gap is slightly underestimated by UHF, except near the diagonal $\Delta v \gtrsim U$ and for $\Delta v=0$  (i.e., in the symmetric dimer) at large $U$, where it is slightly overestimated. 

\begin{figure}
 \centering
    \includegraphics[width=1.0\linewidth]{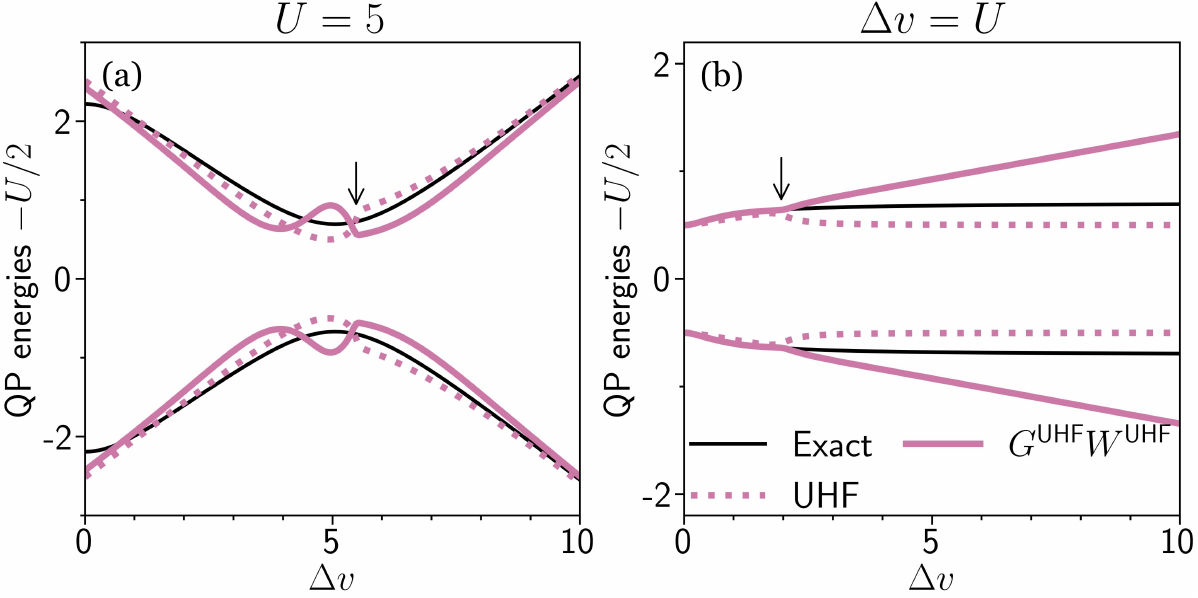}
    \caption{HOMO and LUMO energies calculated  within the $G_0W_0$ approximation in the Hubbard dimer for the UHF starting point, for the (a) $U=5$ and (b) $\Delta v = U$ cuts. The arrow indicates the transition between the spin-polarized (small $\Delta v/U$) and spin-unpolarized (large $\Delta v/U$) ground-states.}
    \label{fig:G0W0_UHF_dimer_1D}
\end{figure}

Similarly to the KS and the RHF cases, the $G_0W_0$ corrections to the gap have the tendency to deteriorate the quality of the UHF starting point, although they still yield the best overall $G_0W_0$ results (see Fig.~\ref{fig:UHF}(d)). The $U=5$ cut (Fig.~\ref{fig:G0W0_UHF_dimer_1D} (a)) reveals that the $G_0W_0$ correction is very small at low $\Delta v/U$, where the UHF gap is already almost exact.
While the largest gap underestimation of UHF occurs at $\Delta v \sim U$, i.e.  at low magnetization, $G_0W_0$ overcorrects the UHF gap error. This overcorrection, which is approximately twice the UHF error for $U=5$, steadily grows for increasing $\Delta v = U$ (Fig.~\ref{fig:G0W0_UHF_dimer_1D} (b)). Notably, the $G_0W_0$ renormalization factors $Z$ are larger with the UHF starting point than with the RHF reference (see Fig.~\ref{fig:G0W0_KSvsRHF_dimer_1D}(c)(d)).

\begin{figure}
 \centering
    \includegraphics[width=1.0\linewidth]{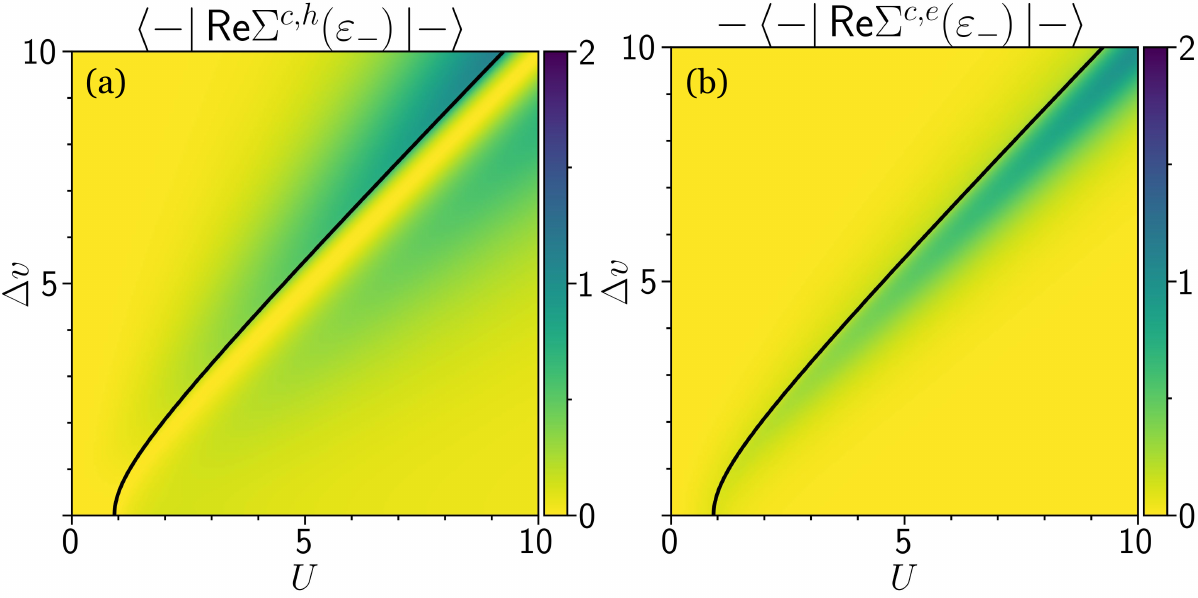}
    \caption{Contributions of (a) $\Sigma^{c,h}$ and (b) $-\Sigma^{c,e}$ for the $G_0W_0$ HOMO correction to the UHF starting point.  The solid line indicates the transition between the spin-polarized (small $\Delta v/U$) and spin-unpolarized (large $\Delta v/U$) ground-states.}
    \label{fig:2D_eh_contributions_G0W0_UHF}
\end{figure}

The $G_0W_0$ correlation self-energy for such a spin-dependent starting point  
is still the sum of two contributions $\Sigma^{c,GW}_\sigma=
\Sigma^{c,h}_\sigma+\Sigma^{c,e}_\sigma$  that can be obtained as  generalisations of Eq.~\eqref{eq:expval_Sigma_G0W0}  (see Appendix~\ref{app:G0W0_self}):
\begin{equation}
\begin{split}
      \Sigma^{c,h}_{\alpha\alpha}(\varepsilon_\alpha^\text{eff}) = & \sum_{\sigma'=\uparrow,\downarrow}\frac{A^\text{RPA}_{\sigma'}U^2}{\Omega^\text{RPA}_{\sigma'}}\left(\Delta n^\text{eff}_\sigma\right)^2 \\
    \Sigma^{c,e}_{\alpha\alpha}(\varepsilon_\alpha^\text{eff}) = & \sum_{\sigma'=\uparrow,\downarrow}\frac{A^\text{RPA}_{\sigma'}U^2}{E_{g,\sigma'}^\text{eff}+\Omega^\text{RPA}_{\sigma'}}\left( \left(\Delta n^\text{eff}_\sigma\right)^2 -1 \right),
\label{eq:expval_Sigma_G0W0_UHF1}
\end{split}
\end{equation}
for $\ket{\alpha}=\ket{-,\sigma}$.
The two terms,  presented in Fig.~\ref{fig:2D_eh_contributions_G0W0_UHF}, are smaller than the ones obtained with RHF or KS energies and orbitals (compare Figs.~\ref{fig:2D_eh_contributions_G0W0_UHF} and~\ref{fig:2D_eh_contributions_G0W0}).
Indeed, although the analytical expression is very similar as for spin-restricted case, all the ingredients differ very much. Moreover, the two terms are sizable in complementary regions of the phase diagram, leading generally to a small correlation self-energy.

While for spin-restricted cases the correlation self-energy depends on the square of the total occupation difference $(\Delta n^\text{eff}/2)^2$, the spin-unrestricted version~\eqref{eq:expval_Sigma_G0W0_UHF1} depends on the square of the two spin-dependent occupation differences $(\Delta n^\text{eff}_\sigma)^2$ separately. 
In particular, in the antiferromagnetic ground-state,  which is obtained for $U \gg \Delta v$, one has $\Delta n_\sigma \neq \Delta n/2$.
In this regime, $\Delta n \to 0$ (see Fig.~\ref{fig:UHF}(a)), similarly to the exact solution, while  $\Delta n_\uparrow \to -1$ (see Fig.~\ref{fig:UHF}(b)) and $\Delta n_\downarrow \to 1$.
As a consequence,  $\Sigma^{c,e} \to 0$, while $\Sigma^{c,h} \neq 0$. 
The resulting behavior is therefore qualitatively different from the spin-restricted approaches, where $\Sigma^{c,h} \to 0$ together with $\Delta n \to 0$ (see Fig~\ref{fig:2D_eh_contributions_G0W0}).

In the UHF case, $\Sigma^{c,e} \to 0$  also in the opposite regime  $\Delta v \gg U$
since $\Delta n_\sigma \to 1$  for both spin components. Therefore,  $\Sigma^{c,e} \neq 0$  only in the intermediate regime $\Delta v \sim U$, where $\Delta n_\sigma \to 0$ and  $\Sigma^{c,h} \to 0$.
In this situation, as for the  KS starting point with the exact $\Delta n$, the $G_0W_0$ gap overestimation grows for increasing $\Delta  v = U$.
Moreover, the large UHF gap together with the large RPA pole for $U\gg \Delta v$ (see Fig.~\ref{fig:G0W0_KSvsRHF_dimer_1D}(e)) are responsible for $\Sigma^{c,h}\to 0$. As a result, the $GW$ self-energy brings a significant correction to the UHF starting point only for $\Delta v \sim U$, where it overcorrects the gap as it does for the other starting points.

Interestingly, replacing $W^\text{UHF}$ by $W^\text{RHF}$ 
worsens the results, since the self-energy becomes larger. Indeed, while  for $\Delta v \gtrsim U$ the  RPA pole energies $\Omega^\text{RPA}_\downarrow$  and amplitudes $A_\uparrow$ are relatively similar between RHF and UHF, $A_\downarrow$  and $\Omega^\text{RPA}_\downarrow$ are, respectively, much larger and smaller in UHF.

In conclusion, the UHF starting point suggests  a possible route to improve the $G_0W_0$ results. Indeed, a better performance is here achieved thanks to the greater flexibility of the self-energy, which is constructed in terms of individual spin components rather than from the full occupation difference.
This successful result stemming from the specific treatment of spin-polarization holds for the asymmetric tetramer (see Appendix~\ref{app:G0W0_UHF}) and might be extrapolated to real materials, where the self-energy could be constructed using smaller pieces separately: e.g., by treating differently the contribution from valence and conduction states, or from electrons with different spatial localisations.

\subsection{Impact of screening beyond the RPA}
\label{sec:beyondWPRA}

\subsubsection{The exact screneed interaction $W$}
\label{sec:exactW}

The  $G_0W_0$ results that we have discussed in the previous section have been obtained with the screened Coulomb interaction $W$ approximated within the RPA (see Eqs.~\eqref{eq:W}-\eqref{eq:RPA}).
In the Hubbard dimer, however, it is also possible to calculate the exact density-density response function $\chi$  from the diagonalisation of the Hamiltonian~\eqref{eq:Hamiltonian_Hubbard} (see Appendix~\ref{app:exactW})
and, therefore, the exact screened interaction $W$, since
\beq
    \chi = P+P U\chi,
    \label{eq:chi_wrt_P}
\eeq
and
\beq
    W = U+U\chi U.
    \label{eq:W_wrt_chi}
\eeq
In the RPA one has $P=P^{\rm RPA}$, Eq.~\eqref{eq:RPA}, which leads to $\chi^{\rm RPA}$ and $W^{\rm RPA}$.

In the asymmetric Hubbard dimer, the exact screened interaction $W$ has two poles in frequency space, $\Omega_2$ and $\Omega_3$, corresponding to the neutral excitations between the ground-state and the second and third excited states. The first excited state $\Omega_1$, instead, gives a vanishing contribution (see Appendix~\ref{app:exactW}). 
The  pole $\Omega_2$ has a single-excitation character and is approximately captured also within the RPA.
The  pole $\Omega_3$, instead, has a double-excitation character and is completely missed by the RPA.  Moreover, it is contributing only for $\Delta v \neq 0$.

Using the exact screened $W$ instead of the RPA $W_0$ in the $GW$ self-energy gives rise to the $G_0W$ approximation, where $G_0$ is still built either with  KS or RHF ingredients and QP energies are calculated as first-order perturbative corrections (see Eq.~\eqref{eq:QPA}) with respect to either mean-field reference.

\begin{figure}
    \centering
    \includegraphics[width=1.0\linewidth]{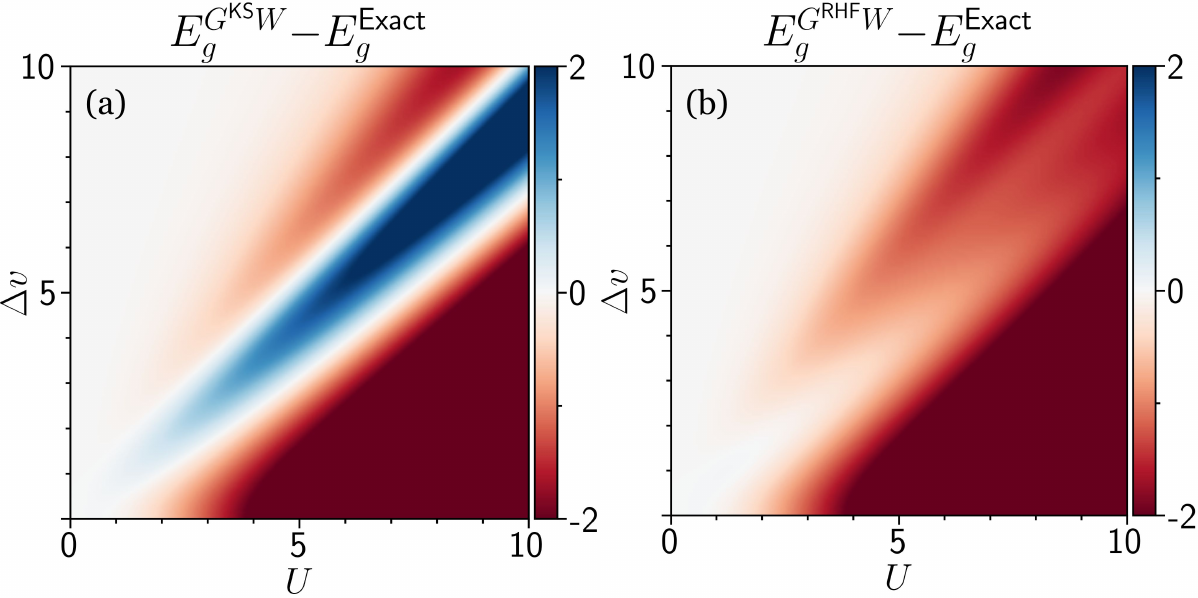}
    \caption{HOMO-LUMO gap error within the $G_0W$ approximation, using (a) KS and (b) RHF starting points.}
    \label{fig:Gap_G0W}
\end{figure}

\begin{figure}
 \centering
    \includegraphics[width=1.0\linewidth]{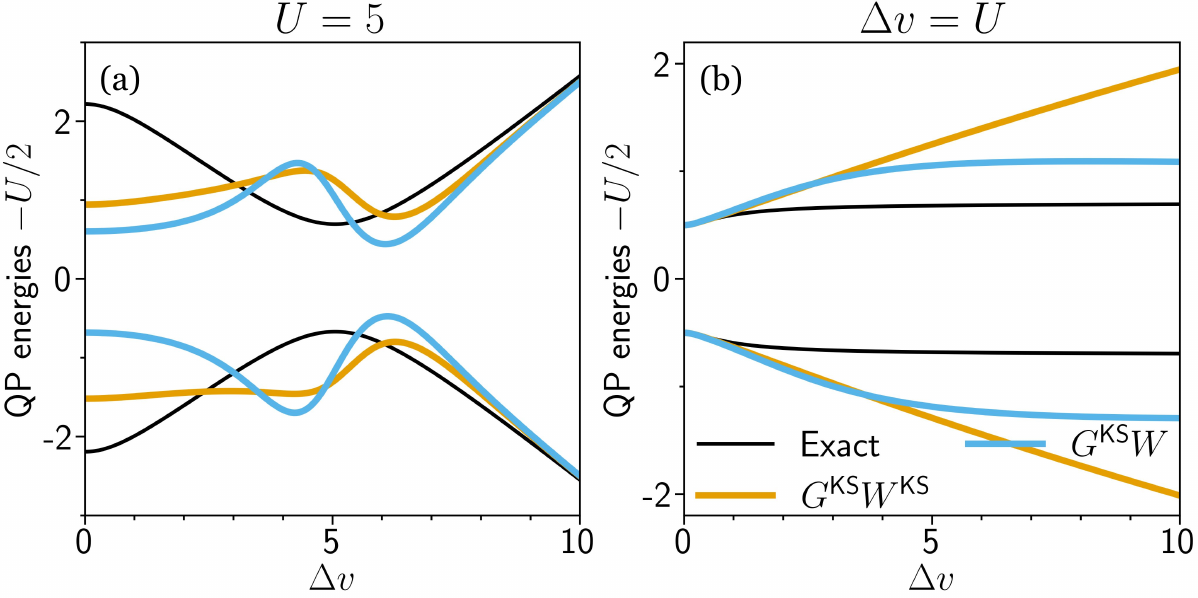}
    \caption{HOMO and LUMO energies calculated  within the $G_0W_0$ and $G_0W$ approximations in the Hubbard dimer for the KS starting point, for the (a) $U=5$ and (b) $\Delta v = U$ cuts.}
    \label{fig:G0W_KS_dimer_1D}
\end{figure}

Fig.~\ref{fig:Gap_G0W} displays the $G_0W$ HOMO-LUMO gap error for the KS and RHF starting points. 
In agreement with prior observations in the symmetric Hubbard  dimer model\cite{ElSahili2024}, we find that replacing the RPA $W_0$ with the exact $W$ increases the errors for both starting points. 
The $G_0W$ corrections to the HOMO and LUMO are indeed worse than the $G_0W_0$ one for the whole $U=5$ cut (Fig.~\ref{fig:G0W_KS_dimer_1D} (a)), with stronger variations in the intermediate regime $\Delta v \sim U$. The crossing between the $G_0W$ energies and the exact ones happens near $\Delta v = U$, at slightly lower $\Delta v$ than $G_0W_0$, which explains the better results for the $\Delta v = U$ cut (Fig.~\ref{fig:G0W_KS_dimer_1D} (a)).

This disappointing result of $G_0W$ has been attributed, in a large variety of situations, to a cancellation of errors between $G_0$ and $W_0$ that no longer happens in the self-energy if only one  component  - in this case the screening - is treated exactly\cite{DelSole1994,Groot1996,Lewis2019,Foerster2024}.

\begin{figure}
 \centering
    \includegraphics[width=1.0\linewidth]{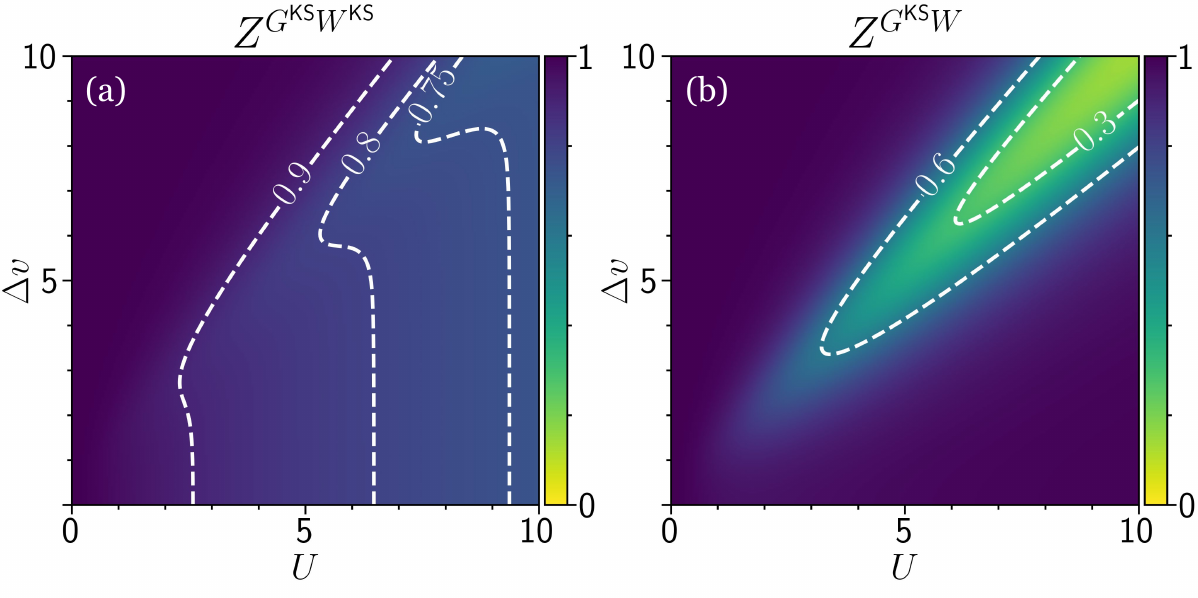}
    \caption{Quasiparticle renormalisation  factor $Z$ for (a) the $G_0W_0$ and (b) the $G_0W$ self-energies.}
    \label{fig:Z_GW}
\end{figure}

The same conclusion also holds for the renormalization factor $Z$, which is a direct proxy for dynamical correlation. Indeed, although they share the same analytical form (compare Eq.~\eqref{eq:Z_G0W0} and Eq.~\eqref{eq:Z_G0W}), the $G_0W_0$ approximation only slightly overestimates $Z$  in the whole parameter space, whereas $G_0W$ largely underestimates $Z$ for $\Delta v \sim U$ and overestimates it for $\Delta v \ll U$ (Fig.~\ref{fig:Z_GW}).

\begin{figure}
 \centering
    \includegraphics[width=1.0\linewidth]{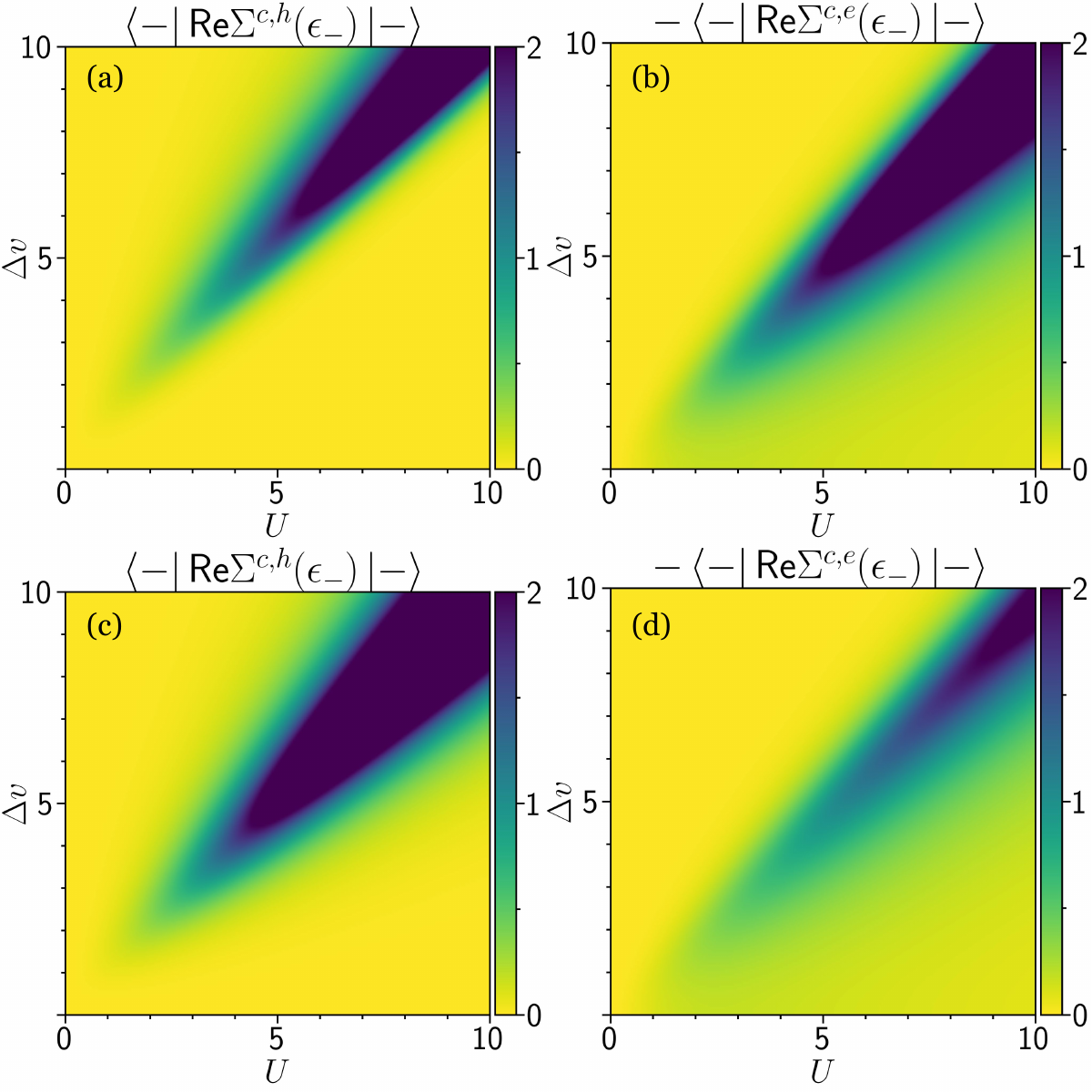}
    \caption{Contributions of (a)(c) $\Sigma^{c,h}$ and (b)(d) $-\Sigma^{c,e}$ for the $G_0W$ HOMO correction to (a)(b) the KS  and (c)(d) RHF  starting points. For the sake of comparison, all panels use the same color bar, which is also the same as for Fig.~\ref{fig:2D_eh_contributions_G0W0}. As a consequence, values are highly saturated along $\Delta v \sim U$, especially for panels (a,b,d).}
  \label{fig:2D_eh_contributions_G0W}
\end{figure}

To analyse in detail the $G_0W$ result, we generalise 
Eq.~\eqref{eq:expval_Sigma_G0W0} for the contributions to the correlation self-energy:
\begin{equation}
\begin{split}
    \Sigma^{c,h}_{\alpha\alpha}(\varepsilon^\text{eff}_\alpha) = & \sum_{s=2,3} \frac{A_s U^2}{\Omega_s}\left(\frac{\Delta n^\text{eff}}{2}\right)^2\\
    \Sigma^{c,e}_{\alpha\alpha}(\varepsilon^\text{eff}_\alpha) = & \sum_{s=2,3} \frac{A_s U^2}{E_g^\text{eff}+\Omega_s}\left( \left(\frac{\Delta n^\text{eff}}{2}\right)^2 -1 \right).
\label{eq:expval_Sigma_G0W}
\end{split}
\end{equation}
Here the sole pole $\Omega^{\text{RPA}}$ of $W_0$ is replaced by a sum over the two poles $\Omega_{s}$ of $W$.
The correlation  contributions to the self-energy are displayed in Fig.~\ref{fig:2D_eh_contributions_G0W} using either the exact KS or RHF starting points. In all cases, they are quite small, except around  the diagonal $\Delta v \sim U$ where they become very large for increasing $\Delta v$ and $U$, and also much larger than the $G_0W_0$ self-energy (see Fig.~\ref{fig:2D_eh_contributions_G0W0}).

\begin{figure}
 \centering
    \includegraphics[width=1.0\linewidth]{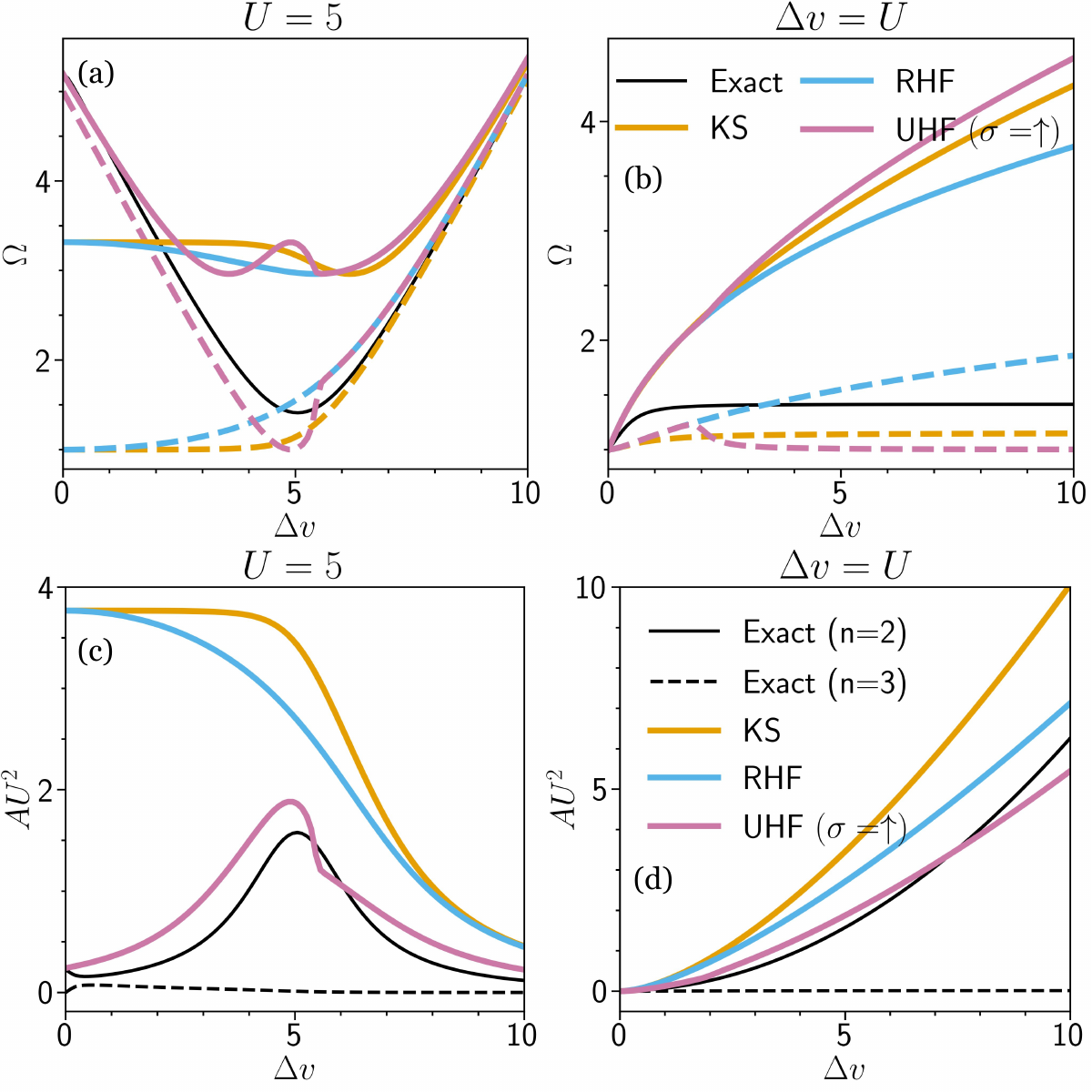}
    \caption{(a-b) Single-excitation pole of $W_0$ (solid lines) for each starting point, and of $W$. The non-interacting neutral excitations are plotted in dashed lines. The double-excitation pole ($n=2$) of $W$ is located well beyond the energy scale of the figures.
    (c-d) Single-excitation amplitudes of $W_0$ and $W$, where the contributions of the $n=2$ and $n=3$ excited states in $W$ are separated.} 
    \label{fig:W_vs_W0}
\end{figure}

In Fig.~\ref{fig:W_vs_W0}(a)(b), the poles of RPA $W_0$ and the exact $W$ with single-excitation character are compared
with the non-interacting neutral excitation energies (which are simply the KS and RHF gaps, represented with dashed lines)
as a function of $\Delta v$ for $U=5$ and $U = \Delta v$, respectively.
For $\Delta v \gtrsim U$, the  single-excitation pole $\Omega_2$ of the exact $W$ 
is much closer to the non-interacting neutral excitation energy, for both KS and RHF starting points, than the RPA neutral excitation energy $\Omega^{\text{RPA}}$.

Fig.~\ref{fig:W_vs_W0}(c)(d) show that
the amplitude $A_3$ of the coupling with the double-excitation pole $\Omega_3$
is always negligible compared to the amplitude $A_2$ of the coupling with
single-excitation pole $\Omega_2$.
Therefore, the behavior of the $G_0W$ self-energy can be understood by considering  the $s=2$ contribution alone.

For small $\Delta v/U$, the single-excitation pole $\Omega_2$ is larger than the RPA energies from both the KS and RHF schemes (see Fig.~\ref{fig:W_vs_W0}(a)), while the corresponding amplitude $A_2$ is much smaller (see Fig.~\ref{fig:W_vs_W0}(c)). 
As a consequence, the $G_0W$ self-energy $\Sigma^c$ is smaller than in the $G_0W_0$ case, and is therefore 
unable to significantly open the mean-field gap in the regime $\Delta v \ll U $.

For $\Delta v \sim U$, $\Omega_2$ is smaller than the RPA poles (see Fig.~\ref{fig:W_vs_W0}(b)), while the amplitude $A_2$ is only slightly lower (see Fig.~\ref{fig:W_vs_W0}(d)), which results in a larger ratio $A_2/\Omega_2$ compared to RPA, explaining why $G_0W$ overshoots the gap even more than $G_0W_0$ in this regime (compare Fig.~\ref{fig:2D_eh_contributions_G0W0} and~\ref{fig:2D_eh_contributions_G0W}).
The very low value of $\Omega_2$ - corresponding to a highly screened interaction - in the diagonal regime $\Delta v \sim U$ results in a large multiplicative factor in Eq.~\eqref{eq:expval_Sigma_G0W} which enhances the variations of the density $\Delta n^\text{eff}$. Since the difference between the KS and RHF densities is maximum in this regime, the $G_0W$ approximation depends even more strongly on the starting point density $\Delta n^\text{eff}$ than the $G_0W_0$ scheme, where a partial (though small) cancellation appears between the errors of $G_0$ and $W_0$.
 
In this case, a much better result would be obtained if $\Sigma^{c,h}$ and $\Sigma^{c,e}$ compensated each other, resulting in a smaller $GW$ correction. Instead, with the KS starting point $\Sigma^{c,e}$ is the dominant contribution, and with 
RHF starting point it is $\Sigma^{c,h}$ dominates.

The strong starting-point sensitivity for this screened interaction is also observed in the asymmetric tetramer (see Appendix~\ref{app:G0Wtetramer}), where the overshooting of the gap is even larger in the $\Delta v \sim U$ region.

\subsubsection{Approximated screened interactions beyond the RPA}

Within the linear-response time-dependent density-functional theory \cite{Petersilka1996} (TDDFT) for the Hubbard model, the interacting $\chi$ is related to its non-interacting counterpart $\chi_0$ through the Dyson equation\cite{Aryasetiawan2002}:
\beq
    \chi = \chi_0+\chi_0 (U+f_{\mathrm{xc}})\chi.
    \label{eq:DysonChi}
\eeq
Here $\chi_0=-iG_0G_0$ is built using the exact KS Green's function $G_0$ and $f_{\text{xc}}$ is the xc kernel that accounts for all interaction effects beyond the RPA, for which $f_{\text{xc}}$ is set to 0.

The inversion of Eq.~\eqref{eq:DysonChi} allows for the determination of the exact 
kernel:
\beq
f_{\text{xc}} = \chi^{-1}_0 - \chi^{-1}-U
\eeq
It is here important to note that the inversion is not unique since both  $\chi_0$ and  $\chi$ are singular\cite{Aryasetiawan2002,ElSahili2024}.
For the dimer an analytical expression for $f_{\text{xc}}$ can be obtained (see Appendix~\ref{app:fxc}):
\beq
    f_{\text{xc}}(\omega) = C_1 + C_2\omega^2 + C_3
    \frac{2\w_0}{\w^2-\w_0^2}.
    \label{eq:explicit_fxc}
\eeq
We find that the kernel has three components in frequency space that are proportional to the three coefficients $C_1$, $C_2$, and $C_3$: besides a static term proportional to $C_1$ and a quadratic term proportional to $C_2$, $f_{\mathrm{xc}}$ exhibits a pole at $\w_0$ with the numerator proportional to the coefficient $C_3$. 
The latter contribution creates the double excitation in $\chi$ that is missing in the non-interacting $\chi_0$.
A similar expression for the asymmetric dimer has  been also derived in Ref. \cite{Carrascal2018}, where the definition of the static term also includes the static part of the pole term to give the adiabatically exact approximation.

\begin{figure}
    \centering
    \includegraphics[width=1.0\linewidth]{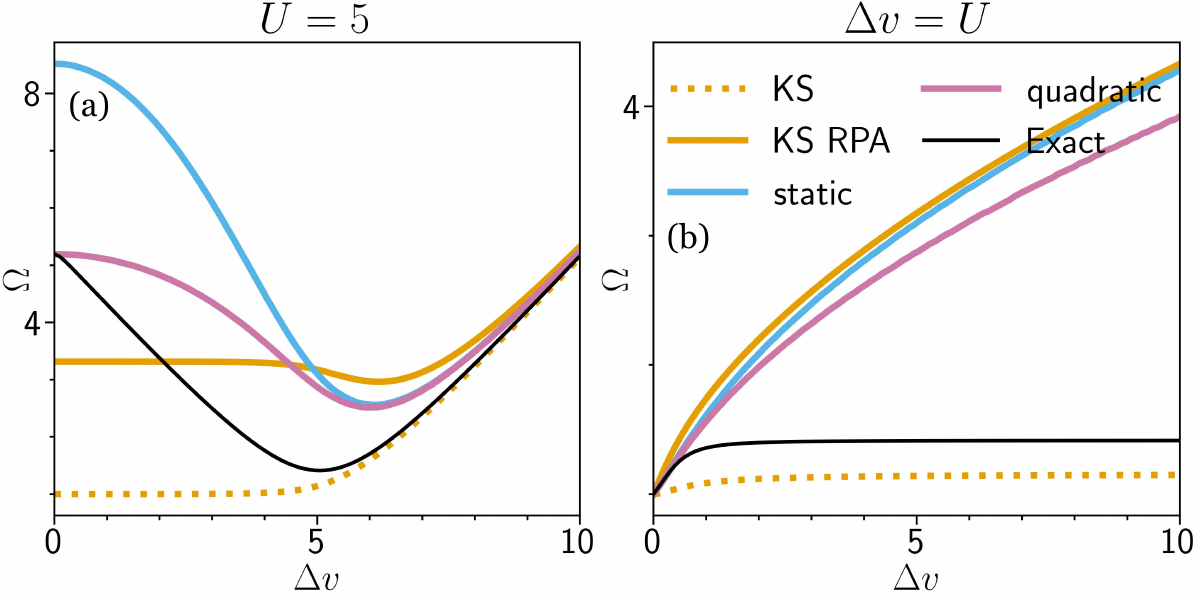}
    \caption{Energy of the single-excitation pole $\Omega_2$ of $W$, for increasing complexity in $f_{\mathrm{xc}}$ as a function of $\Delta v$ for (a)  $U=5$ (b) $U=\Delta v$.
    The non-interacting KS response function $\chi_0$ is compared to the RPA (where $f_{\mathrm{xc}}=0$), and to a static approximation to  $f_{\mathrm{xc}}$   (Eq.~\eqref{eq:explicit_fxc} with $C_2=C_3=0$), a quadratic approximation to  $f_{\mathrm{xc}}$   (Eq.~\eqref{eq:explicit_fxc} with $C_3=0$) and to the exact result (with the full $f_{\mathrm{xc}}$  in Eq.~\eqref{eq:explicit_fxc}).}
    \label{fig:PolesW_fxc_contributions}
\end{figure}

Fig.~\ref{fig:PolesW_fxc_contributions}(a)(b) shows the energy of the single-excitation pole $\Omega_2$, calculated with different approximations to $f_{\mathrm{xc}}$,
as a function of $\Delta v$ for $U=5$ and $U=\Delta v$, respectively. 
In particular, the exact transition energy $\Omega_2$ is compared to the independent-particle approximation within KS (i.e., setting $\chi=\chi_0$ in Eq.~\eqref{eq:DysonChi}), the RPA (i.e., $f_{\mathrm{xc}}=0$ in Eq.~\eqref{eq:DysonChi}), the static approximation to $f_{\mathrm{xc}}$, where $C_2$ and $C_3$ have been set to 0 in Eq.~\eqref{eq:explicit_fxc}, and the quadratic approximation to  $f_{\mathrm{xc}}$, where only $C_3$ has been set to 0 in Eq.~\eqref{eq:explicit_fxc}.

In Fig.~\ref{fig:PolesW_fxc_contributions}(a) when $\Delta v \gtrsim U$ the difference between the RPA and the static approximation to $f_{\mathrm{xc}}$ is similar to the difference between the exact result and the quadratic approximation to $f_{\mathrm{xc}}$. This implies that in this regime
the static term $C_1$ and the pole term $C_3$ are comparable in size. 
In the limit $\Delta v \gg U$, the exact result tends to the KS transition energy and the various terms vanish.
Instead, in the symmetric limit $\Delta v \to 0$, one has that $C_3 \to 0$:  no double-excitation is present in the symmetric dimer \cite{ElSahili2024} and correspondingly the quadratic approximation becomes exact. The static term alone largely overshoots the transition energy in this regime, as discussed in Ref. \cite{Carrascal2018}.
Fig.~\ref{fig:PolesW_fxc_contributions}(b) shows that  
the pole term $C_3$ gives  by far the largest contribution for $\Delta v = U$.
Indeed, the exact transition energy is far from the results obtained with both the static and quadratic approximations to $f_{\mathrm{xc}}$, which remain too close to the RPA.

While the $C_2$ and $C_3$ terms of $f_{\mathrm{xc}}$ always reduce the transition energy, the static term $C_1$ is also negative for $\Delta v > U$, but becomes positive for $\Delta v < U$. 
The physical effect of the TDDFT kernel $f_{\mathrm{xc}}$ is often analysed in terms of two components\cite{Stubner2004,Bruneval2005,Gatti2007}: the first component $f^{(1)}_{\mathrm{xc}}$ plays the role of band gap opening from the KS  gap to the exact one, while the second component $f^{(2)}_{\mathrm{xc}}$ encodes excitonic effects that instead tend to reduce neutral excitation energies.
Therefore, the fact that for  $\Delta v < U$ the static term $C_1$ is positive results from the fact that in this regime the KS HOMO-LUMO gap is much smaller than the exact one (see Fig.~\ref{fig:KS}(b)) and the positive $f^{(1)}_{\mathrm{xc}}$ term dominates over the negative $f^{(2)}_{\mathrm{xc}}$.

\begin{figure}
    \centering
    \includegraphics[width=1.0\linewidth]{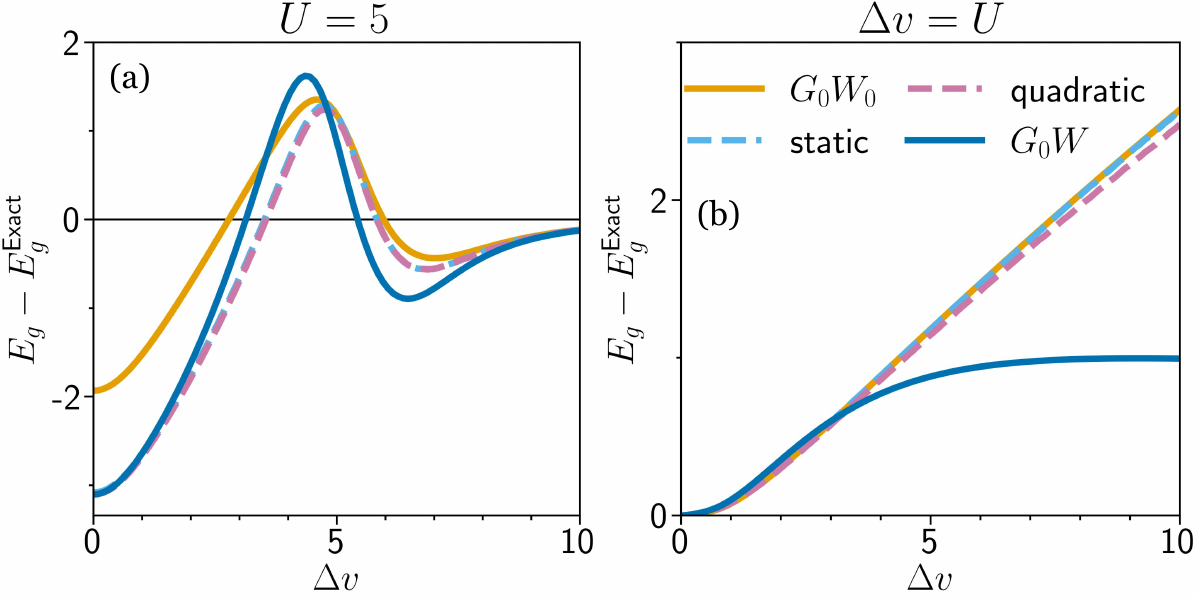}
    \caption{HOMO-LUMO gap within the $G_0W$ approximation for increasing complexity in $f_{\mathrm{xc}}$ (Eq.~\eqref{eq:DysonChi}) for the KS starting point, for the (a) $U=5$ and (b) $\Delta v = U$ cuts. The RPA case $f_{\mathrm{xc}}=0$ gives back the $G_0W_0$ approximation.}
    \label{fig:GapG0W_fxc_contributions}
\end{figure}

Intermediate flavors of the $GW$ approximation between $G_0W_0$ and $G_0W$ can be analysed by successively incorporating the three components of $f_{\mathrm{xc}}$ from Eq.~\eqref{eq:DysonChi} in  the calculation of the screened interaction $W$. The resulting gap errors are shown in Fig.~\ref{fig:GapG0W_fxc_contributions}. 
Consistently with the effect of the $f_{\mathrm{xc}}$ components on the energy $\Omega_2$, the pole term $C_3$ of $f_{\mathrm{xc}}$ gives by far the main contribution for $\Delta v = U$ (see Fig.~\ref{fig:GapG0W_fxc_contributions}(b)). It remains dominant also in the other regimes except for $\Delta v \to 0$ where $C_3\to 0$ and the static term $C_1$ dominates instead.
The static approximation to $f_{\mathrm{xc}}$ results in a drastic underscreening of the Coulomb potential in the Mott regime $\Delta v \ll U$.
Interestingly, the gap error in $G_0W$ is the lowest for $\Delta v = U$; however, this is a coincidence due to its sign changing very near the diagonal (see Fig.~\ref{fig:Gap_G0W}(a)).

\subsubsection{Test-charge--test-electron screened interaction $\tilde W$}

The bad performance of the $G_0W$ approximation suggests that the $GW$ self-energy should be built, in a ``best $G$ best $W$'' philosophy,  by making a consistent choice of approximations for the Green's function and the screened interaction for the $GW$ self-energy \cite{ElSahili2026,DelSole1994}.
Here we consider the choice of KS Green's function $G_0$ and we therefore introduce the corresponding best choice for the screened interaction \footnote{ In Ref. \cite{ElSahili2026} it was shown that to be fully consistent one should use the first-order expansion of $v^{xc}$ with respect to $\tilde W$ in Eq. \eqref{eq:QPA} instead of the full $v^{xc}$.}.

By definition,  $W$ describes a screened potential generated, through the variation of the classical Hartree potential, by an external classical (test) charge and felt by a test charge. For this reason, $W$ is often called the test-charge--test-charge (TC-TC) screening.
The TC-TC screening depends on the total charge of the system and not on the charge that has to be screened: this is known as the ``self-screening'' problem of the $GW$ approximation\cite{Nelson2007,Romaniello2009,Aryasetiawan2012}.

A test-charge--test-electron (TC-TE) screened interaction $\tilde W$ can be defined by including also the variation of KS xc potential $v^{\mathrm{xc}}$, i.e., considering the fermionic nature of the second charge\cite{Hybertsen1986,DelSole1994}.
In the Hubbard model one has
\beq
   \tilde W = U+(U+f_{\mathrm{xc}})\chi U.
    \label{eq:Wtilde}
\eeq
instead of the TC-TC screened potential $W$ defined in Eq.~\eqref{eq:W}.
The self-energy $\Sigma^{\mathrm{xc}, G\tilde{W}}=iG_0\tilde{W}$
constructed using this TC-TE screened interaction $\tilde{W}$ contains an approximated, two-point, vertex correction to the $GW$ self-energy~\eqref{eq:GW_self},  which is neglected even when the exact screened interaction $W$ is used as in Sec.~\ref{sec:exactW}.
The $G\tilde{W}$ approximation is self-screening free for one electron when the exact $\tilde W$ is used\cite{Romaniello2009}.
Within the MBPT framework, one should consider the induced 
xc potential being the self-energy $\Sigma^{\mathrm{xc}}$ itself. The variation of a nonlocal potential would give rise to a more cumbersome three-point vertex correction\cite{Martin2016,Romaniello2012,Maggio2017}. 

\begin{figure}
 \centering
  \includegraphics[width=0.5\linewidth]{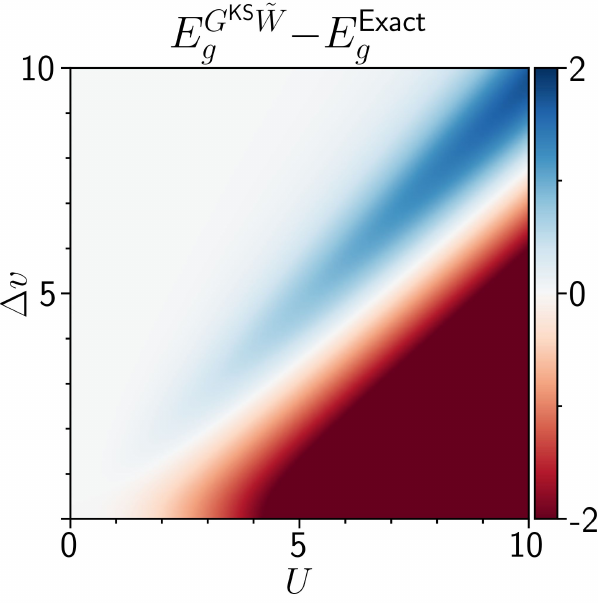}
  \caption{HOMO-LUMO gap within the $G_0\Tilde{W}$ approximation using the KS starting point.}
  \label{fig:Gap_G0Wtilde}
\end{figure}

Fig.~\ref{fig:Gap_G0Wtilde} shows that the $G_0\tilde W$ approximation, using the perturbative approach Eq.~\eqref{eq:QPA} gives the smallest errors for the HOMO-LUMO gaps among all the approximations considered so far. In particular, it improves the gap in the large $\Delta v / U $ regime. 
This result confirms previous findings that corrections to the screened interaction $W$ beyond the RPA and to the self-energy beyond the $GW$ approximation (Eq. ~\eqref{eq:GW_self}) cancel to large extent\cite{Mahan1989,Bruneval2005,Maggio2017,Foerster2024,Kotani2007,Bobbert1994,Vlcek2019}.

\begin{figure}
 \centering
    \includegraphics[width=1.0\linewidth]{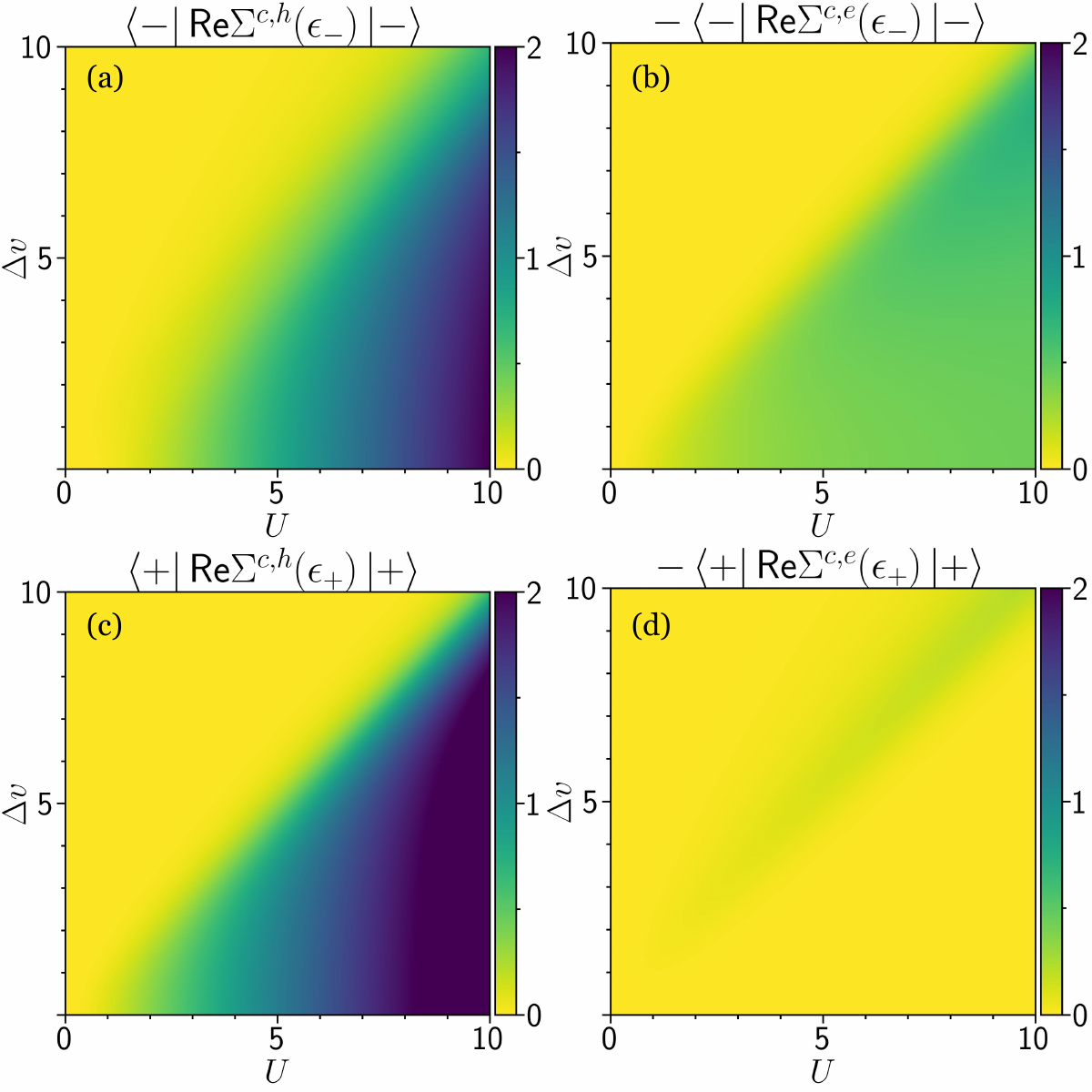}
    \caption{Contributions of (a)(c) $\Sigma^{c,h}$ and (b)(d) $-\Sigma^{c,e}$ for the $G_0\tilde W$ (a)(b) HOMO and (c)(d) LUMO corrections to the KS starting point.}
    \label{fig:2D_eh_contributions_G0Wtilde}
\end{figure}

The correlation contribution to the self-energy within $G_0\tilde W$ is displayed in Fig.~\ref{fig:2D_eh_contributions_G0Wtilde}. Because of the frequency dependence of $f_{\mathrm{xc}}$, the integration $\int d\omega'G_0(\omega+\omega')\tilde W(\omega')$ leads to additional terms in the self-energy (see Appendix~\ref{app:G0Wtilde_self}). In particular, the quadratic term $C_2\omega^2$ in Eq.~\eqref{eq:explicit_fxc} adds a local and static term to $\Sigma^{c,h}$, which turns out to be proportional to the exchange self-energy:
\beq
    \Delta \Sigma^c = \left(2C_2 \sum_s A_{s} \Omega_s\right) \Sigma^{\mathrm{x}}.
\eeq
Since this term has no counterpart in $\Sigma^{c,e}$, it creates an imbalance between $\Sigma^{c,h}$ and $\Sigma^{c,e}$, and thus between the HOMO and LUMO.  At variance with $G_0W_0$ and $G_0W$, see Eqs.~\eqref{eq:expval_Sigma_G0W0} and~\eqref{eq:expval_Sigma_G0W}, for $G_0\tilde{W}$ one has:
$  \bra{-}\Sigma^{c,h}(\varepsilon_-)\ket{-} \neq   -\bra{+}\Sigma^{c,e}(\varepsilon_+)\ket{+}$ and 
$  \bra{-}\Sigma^{c,e}(\varepsilon_-)\ket{-} \neq   -\bra{+}\Sigma^{c,h}(\varepsilon_+)\ket{+}$.
Except for the static term $\Delta \Sigma^c$, the correlation part of the $G_0\tilde W$ self-energy can be still expressed as a function $\Delta n$ as in Eqs.~\eqref{eq:expval_Sigma_G0W0} and~\eqref{eq:expval_Sigma_G0W}.

The role of $\Delta \Sigma^c$ is evidenced by the fact that $\Sigma^{c,h}$ is dominant at low $\Delta v/U$, despite $\Delta n$ vanishing in this regime. Since $\Sigma^{c,e}$ is also dominant for $\Delta v < U$ with opposite sign to $\Sigma^{c,h}$, a partial cancellation of the two terms of $\Sigma^{c}$ occurs for the HOMO. The dominant contribution becomes the subtraction of $v^c$ in Eq.~\eqref{eq:QPA}. For the LUMO, $\Sigma^{c,h}$ is largely dominant because of $\Delta \Sigma^c$ and successfully corrects the KS LUMO in the correlated regime $\Delta v \ll U$.

\begin{figure}
 \centering
    \includegraphics[width=1.0\linewidth]{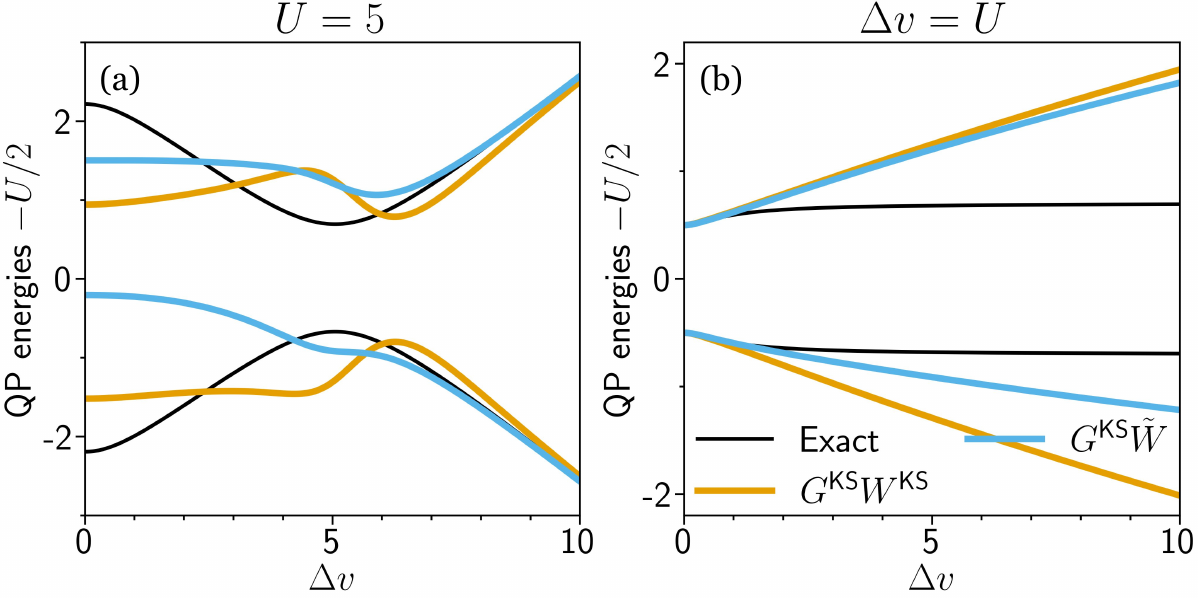}
    \caption{HOMO and LUMO energies within the $G_0W_0$ and $G_0\tilde W$ approximations using the KS starting point, for the (a) $U=5$ and (b) $\Delta v = U$ cuts.}
    \label{fig:vc_separated}
\end{figure}

The different treatment of the HOMO and LUMO for $\Delta v \lesssim U$, due to the electron/hole imbalance arising from  the quadratic term $C_2$, is clearly visible in Fig.~\ref{fig:vc_separated}. The LUMO is globally better described with $G_0\tilde W$ while the HOMO is much better described with $G_0W_0$ (except right at $\Delta v = U$).  Similar findings were obtained in Ref. \cite{Vlcek2019} where nonlocal vertex corrections improve the LUMO energy of several molecules.

\begin{figure}
    \centering
    \includegraphics[width=1.0\linewidth]{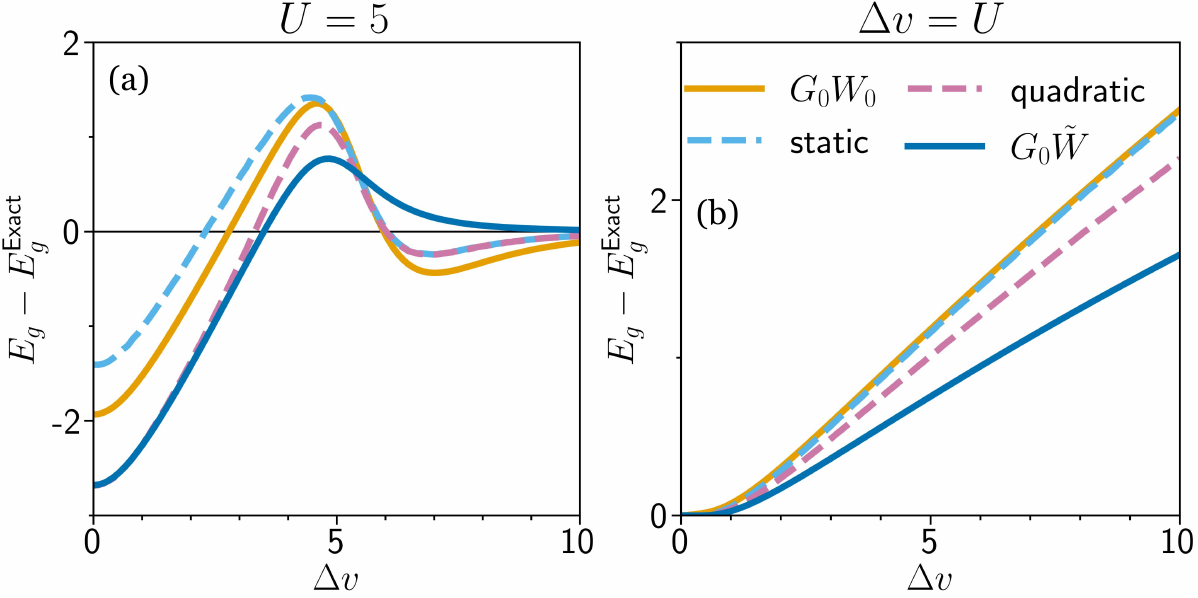}
    \caption{HOMO-LUMO gap within the $G_0\tilde W$ approximation for increasing complexity in $f_{\mathrm{xc}}$ (in both $\tilde W$ and $\chi$) for the KS starting point, for the (a) $U=5$ and (b) $\Delta v = U$ cuts. The RPA case $f_{\mathrm{xc}}=0$ gives back the $G_0W_0$ approximation. The static and quadratic term are in dashed lines for more visibility.}
    \label{fig:GapG0Wtilde_fxc_contributions}
\end{figure}

In Fig.~\ref{fig:GapG0Wtilde_fxc_contributions} we also analyse how each contribution of the three components of $f_{\mathrm{xc}}$ (see Eq.~\eqref{eq:explicit_fxc}) 
to the TC-TE screened interaction $\tilde W$ (in both Eqs.~\eqref{eq:DysonChi} and~\eqref{eq:Wtilde}) affects the 
the $G_0\tilde W$ gap.  The static term $C_1$ improves the gap in all regimes, but the quadratic term $C_2$ deteriorates it at low $\Delta v$. Finally, the pole term $C_3$ greatly improves the gap in the intermediate and high $\Delta v$ regimes, which highlights the importance of the full dynamical kernel for the vertex corrections

In conclusion, the $G_0\tilde W$ approximation turns out to be the most successful approximation for the HOMO-LUMO gap, especially in the regime $\Delta v \gtrsim U$. It also suggests that a further improvement could be obtained by a better treatment of electrons and holes separately, by using more advanced, three-point, vertex functions.

\section{Discussion}

While, by construction, spin-restricted mean-field Hamiltonians produce an overall underestimated HOMO-LUMO gap of $2t$ in the symmetric dimer ($\Delta v = 0$), they become good approximations to the true HOMO-LUMO gap for $\Delta v \gtrsim U$. By contrast, the popular $GW$ approximation deteriorates the gap in this regime and has a pathological behavior for $\Delta v \sim U$ when a KS starting point is used. The strength of the $G_0W_0$ correction lies in its capacity to open the gap in the Mott regime $\Delta v \ll U$, though it is outperformed by the spin-unrestricted HF approximation. A significant improvement of the $GW$ scheme for $\Delta v \gtrsim U$ is achieved by including a two-point vertex correction both to the screened potential and the self-energy.
Considering the range of parameters for which correlations in the dimer are similar to those in typical bulk semiconductors such as silicon, i.e $Z\sim 0.6-0.8$, the regime $\Delta v \gtrsim U$ is particularly relevant (see Fig.~\ref{fig:ExactSpectral}(c)).

\begin{figure}
 \centering
    \includegraphics[width=1.0\linewidth]{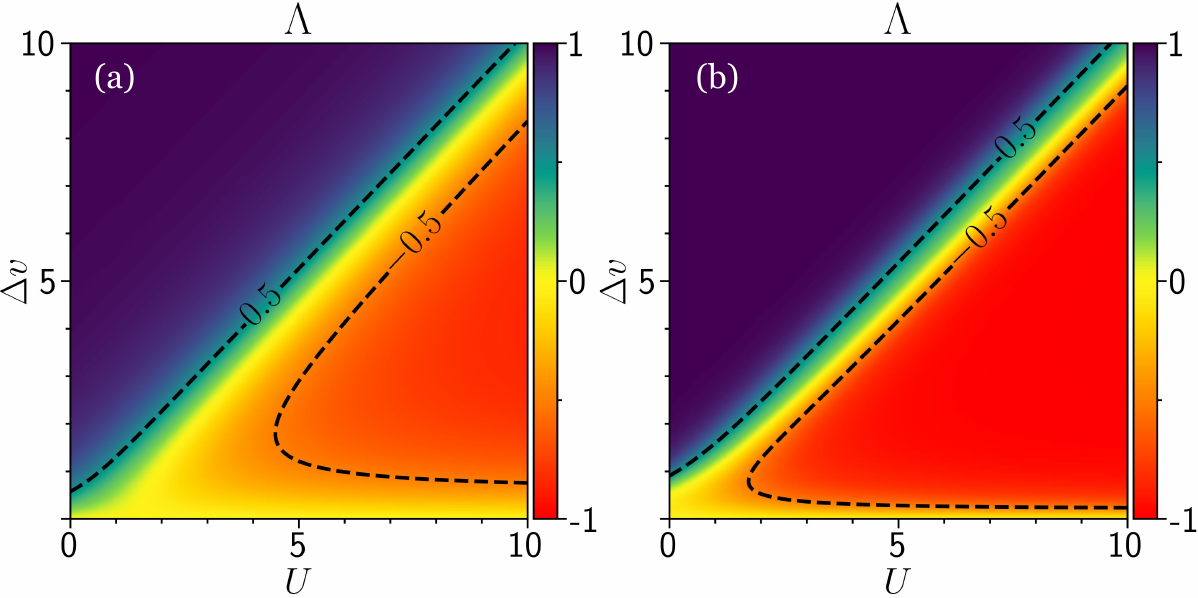}
    \caption {Localization of the HOMO peak, $\Lambda_-$,  as a function of $U$ and $\Delta v$, for the (a) asymmetric Hubbard dimer and (b) tetramer.}
    \label{fig:Lambda}
\end{figure}

Moreover, one can view asymmetric Hubbard dimers as the simplest, idealized, heterointerface models.
In this case, a key observable for optoelectronic applications such as photovoltaic cells or LEDs is the energy-level alignment between the two materials forming the interface. The definition of this  band offset implicitly assumes that one can attribute different energy levels to each side of the interface.
In particular, in the Hubbard dimer, the HOMO-LUMO gap can be interpreted as the energy offset between the two sites when the local spectral function $\mathcal{A}_{ii}$ on each site is dominated by either the HOMO or the LUMO. This QP localization can be evaluated via
\beq
    \Lambda_\pm = \mp\frac{\mathcal{A}_{11}(\varepsilon_\pm)-\mathcal{A}_{22}(\varepsilon_\pm)}{\mathcal{A}_{11}(\varepsilon_\pm)+\mathcal{A}_{22}(\varepsilon_\pm)},
    \label{eq:Lambda}
\eeq
where $\varepsilon_-$ and $\varepsilon_+$ are the exact HOMO and LUMO energies, respectively.
We find that $\Lambda_-=\Lambda_+$.
$\Lambda_\pm$ is 1 when the HOMO lies on site 1 and the LUMO on site 2, and -1 in the opposite case.
Fig.~\ref{fig:Lambda}(a) shows that the  QP excitations are very localized in the regime $\Delta v \gg U$ where $\Delta n \to 2$ and $Z_\pm \to 1$, as well as in the Mott regime $\Delta v \ll U$, where, however, $Z_\pm \to 0$. 
In contrast, they are  delocalized in the intermediate regime $\Delta v \sim U$ where $\Lambda_\pm \sim 0$, making it difficult to attribute to the HOMO-LUMO gap the meaning of band offset as well.

This phenomenon is commonly observed in real systems, where the bands of both bulk materials hybridize near the interface, and it becomes necessary to increase the size of the interface model in order to recover the bulk behaviour of the local density of states (LDOS) far away from the interface. In our case, this can be achieved by including more sites to our model. Fig.~\ref{fig:Lambda}(b) shows $\Lambda_i$ for any of the four QP peaks, where $\mathcal{A}_{22}$ in Eq.~\eqref{eq:Lambda} is replaced by $\mathcal{A}_{44}$. The transition between localized to delocalized QP is even more abrupt, but the parameters for which the band offset can be defined ($\Lambda>0.5$) stay the same.

\section{Conclusions}

Simple Hamiltonian models with few degrees of freedom are an ideal playground for the benchmark of approximate methods of electronic structure theory.
In this spirit, here we have considered the exactly solvable asymmetric Hubbard dimer across its parameter space, identified by the competition between hopping, onsite Hubbard  interaction $U$ and intersite potential difference $\Delta v$. 
We have analysed in detail the sources of errors of standard mean-field and $GW$ approximations of MBPT for the determination of HOMO-LUMO gap.

In particular, we have derived analytical expressions of the electron and hole correlation contributions to the $GW$ self-energy in terms of the site-occupation differences $\Delta n$, which in a lattice model plays the same role as the electronic density in materials.
This explicit formulation of the $GW$ self-energy highlights the starting-point dependence of the $G_0W_0$ perturbative scheme, where we have compared the exact Kohn-Sham and the Hartree-Fock mean-field ingredients. We have found that the electron term dominates for $\Delta v > U$, while the hole term dominates for $\Delta v < U$.
Interestingly, using the exact occupations as input to the self-energy worsens the HOMO-LUMO gap.
This suggests that the behavior of the $G_0W_0$ self-energy relies on a subtle balance of error cancellations.
The best performance of the $G_0W_0$ scheme is achieved by treating the two spin polarizations separately, which occurs for the antiferromagnetic solution within the unrestricted Hartree-Fock approximation.  
In this way, the $G_0W_0$ self-energy acquires a larger flexibility, being constructed in terms of the spin-resolved occupations $\Delta n_\sigma$  instead of the total occupations $\Delta n$.

In agreement with previous findings in the literature, we have found that replacing the RPA screened interaction $W_0$ with the exact test-charge test-charge screened interaction $W$ within the $G_0W$ scheme worsens the HOMO-LUMO gaps.
Instead, the test-charge test-electron screened interaction $\tilde W$ in the $G_0\tilde W$ self-energy gives the best results. $\tilde W$ is here calculated using the exact exchange-correlation kernel $f_{\mathrm{xc}}$ of TDDFT.
In particular, the dynamical contribution to $f_{\mathrm{xc}}$ associated with its poles turns out to be crucial for improving the description of the gap for $\Delta v \gtrsim U$.
The $G_0\tilde W$ self-energy has an additional term that is proportional to the Fock exchange and leads to different corrections for the HOMO and LUMO energies. While the HOMO remains highly overestimated for $\Delta v < U$, the description of the LUMO is globally improved in all regimes.

The asymmetric Hubbard dimer offers therefore a promising platform for the diagnosis of other approximations of MBPT beyond $GW$, including high-order expansions and vertex corrections, and alternative approaches. This additional analysis is left for a future study.

\section*{Acknowledgements}

We acknowledge stimulating discussions with Abdallah El-Sahili,
Lucia Reining, and Kossi Kety.
This research was funded by the Agence Nationale de la Recherche under the France 2030 programme, MINOTAURE project, Grant \# ANR-22-PETA-0015.

\section*{Data availability}
\noindent The data that support the findings of this study are openly available on Zenodo at: \url{https://doi.org/10.5281/zenodo.23100291} \\
The code for calculating the exact and approximate QP energies in the Hubbard dimer are available on Zenodo at: \url{https://doi.org/10.5281/zenodo.23734647}

\appendix

\section{Exact results}
\label{app:exact}

\subsection{Non-interacting case $U=0$}
In the non-interacting case, the Hubbard Hamiltonian for $S_z=0$, see Eq. ~\eqref{eq:Hamiltonian_Hubbard}, becomes the sum of two single-electron Hamiltonians.
In the single-electron site-basis $(\ket{1}, \ket{2})$, where $\ket{i}$ corresponds to the electron being on site $i$, their eigenstates read
\begin{align}
    \ket{-} &= \cos \rho \: \ket{1} + \sin \rho \: \ket{2} \\
    \ket{+} &= \sin \rho \: \ket{1} - \cos \rho \: \ket{2},
    \label{eq:N=1_eigenstates}
\end{align}
with $\tan \rho = -\Delta v/2t+\sqrt{1+(\Delta v/2t)^2}$. The two corresponding eigenvalues are
\beq
\varepsilon_\pm = \pm \frac{1}{2}\sqrt{(2t)^2+(\Delta v)^2} + \xcancel{\frac{v_1+v_2}{2}},
\label{eq:N=1_eigenvalues}
\eeq
where by convention the last term is 0.
Defining the two-electron site-basis in the subspace $S_z=0$, $(\ket{\uparrow\downarrow,0}, \ket{\uparrow,\downarrow}, \ket{\downarrow,\uparrow}, \ket{0,\uparrow\downarrow})$, the full non-interacting ground-state wave function is therefore the Slater determinant:
\beq
    \begin{split}
    \ket{\Psi_0(U=0)} = &\cos^2 \rho \ket{\!\uparrow\downarrow,0} + \sin^2 \rho \ket{0,\uparrow\downarrow} \\
    &+ \cos\rho\sin\rho (\ket{\!\uparrow,\downarrow}-\ket{\!\downarrow,\uparrow}),
    \label{eq:N=1_ground-state}
    \end{split}
\eeq
and the ground-state energy is $E_0=2\varepsilon_-$.
The ground-state site occupation difference is the expectation value of the operator $\Delta \hat{n} = \hat{n}_1-\hat{n}_2$:
\beq\begin{split}
    \Delta n &= \bra{\Psi_0}\Delta\hat{n} \ket{\Psi_0} = 2\cos^4\rho - 2\sin^4\rho\\
    &= 2\frac{1-\tan^2\rho}{1+\tan^2\rho} = \frac{2\Delta v}{\sqrt{4t^2 + \Delta v^2}} \,.
    \label{eq:N=1_Delta_n_2}
\end{split}\eeq

\subsection{Interacting case $U\neq 0$}

The Hubbard Hamiltonian~\eqref{eq:Hamiltonian_Hubbard} can be expressed in the two-electron site-basis as a 4$\times$4 matrix.
The explicit analytical expressions for the exact total energies, eigenstates and site occupations can be found, for example,  in Ref. \cite{Vanzini2018}.
Results for the symmetric limit $\Delta v=0$ can be found in Ref. \cite{Romaniello2009}.

The case of $N=3$ electrons is identical to the case of $N=1$ (i.e, without interaction, see Eqs.~\eqref{eq:N=1_eigenstates}\eqref{eq:N=1_eigenvalues}) with a Fermi level shifted by $U$.

In the Hubbard dimer with $N=2$ electrons, the time-ordered one-body Green's function at $T=0$~K in the Lehmann representation  reads:
\beq\begin{split}
    G^{N=2}_{ij\sigma}(\omega) &= \sum_{n=0}^3 \frac{\bra{\Psi_0^{N=2}}c_{i\sigma}\ket{\Psi_n^{N=3}}\bra{\Psi_n^{N=3}}c_{j\sigma}^\dagger \ket{\Psi_0^{N=2}}}{\omega -(E_n^{N=3}-E^{N=2}_0)+i\eta}\\
    & + \sum_{n=0}^3 \frac{\bra{\Psi_0^{N=2}}c^\dagger_{i\sigma}\ket{\Psi_n^{N=1}}\bra{\Psi_n^{N=1}}c_{j\sigma} \ket{\Psi_0^{N=2}}}{\omega-(E^{N=2}_0 - E_n^{N=1})-i\eta} \:,
\label{eq:Lehmann}
\end{split}\eeq
where the sums run over the 4 (spin-degenerate) eigenstates of the $N=1$ and $N=3$ systems.
The poles are the addition and removal energies, which are independent of the site indices $i$ and $j$. Therefore, the local spectral functions $\mathcal{A}_{ii}(\omega)=\frac{1}{\pi} |\text{Im}G_{ii}(\w)|$ for $i=1,2$ have peaks at the same energies but with different intensities, which are related to the different Lehmann amplitudes at the numerator of $G^{N=2}_{ij\sigma}(\omega)$.
The Lehmann amplitudes also define the localisation character of the QP states through Eq.~\eqref{eq:Lambda}. Their analytical expression in the half-filled asymmetric dimer can be found in Ref. \cite{Crisostomo2024}.

\section{Mean-field results}

The mean-field eigenstates are given by~\eqref{eq:N=1_eigenstates} where $\rho$ is replaced by $\rho^\text{eff}$, defined by $\tan \rho^\text{eff} = -\Delta v^\text{eff}/2t+\sqrt{1+(\Delta v^\text{eff}/2t)^2}$.

\subsection{Hartree-Fock in practice} \label{app:HF}

The RHF potential is an explicit function of the occupations $n_i$: $v_i^\text{RHF}=v_i+Un_i/2$. Therefore the potential difference is
\beq
    \Delta v^\text{RHF} = \Delta v - U\frac{\Delta n^\text{RHF}}{2}.
    \label{eq:dvRHF2}
\eeq
The RHF equation has to be solved self-consistently. 
Starting with $\Delta n=0$, one finds at the first iteration $\Delta v^\text{RHF}=\Delta v$, i.e., the non-interacting external potential. At each iteration, a new $\Delta n$ is calculated with~\eqref{eq:N=1_Delta_n_2} where $\Delta v$ is substituted by the HF potential of the previous iteration.

The solution of the UHF equation is similar, but for a spin-dependent potential $\Delta v^\text{UHF}_\sigma$, depending on the spin-dependent occupations $n_{i,\sigma}$: $\Delta v^\text{UHF}_\sigma = \Delta v-Un_{i,\Bar{\sigma}}/2$, where $\Bar{\sigma}$ is the opposite of spin $\sigma$. Introducing the magnetization $m_i = n_{i,\uparrow}-n_{i,\downarrow}$, this potential can be rewritten as:
\beq
    \Delta v^\text{UHF}_{\sigma} = \Delta v - \frac{U}{2}(\Delta n - \sigma \Delta m),
    \label{eq:dvUHF}
\eeq
and the self-consistent calculation is now done for the two quantities $\Delta n = \sum_\sigma \Delta n_\sigma$ and $\Delta m = \sum_\sigma \sigma \Delta n_\sigma$, where
\beq
    \Delta n_\sigma = \frac{\Delta v^\text{UHF}_{\sigma}}{\sqrt{4t^2 + (\Delta v^\text{UHF}_{\sigma})^2}}.
\eeq
Starting from $\Delta m=2$ (anti-ferromagnetic phase) and $\Delta v=0$, this set of equations naturally converges after a few iterations to the UHF ground-state, which is anti-ferromagnetic for $\Delta v \lesssim U$, and paramagnetic otherwise, coinciding with the RHF ground-state.

\subsection{Exact Kohn-Sham scheme}\label{app:ExactKS}

On the basis of the Hohenberg-Kohn theorem\cite{Hohenberg1964}, the exact KS system is the unique non-interacting system that has the exact occupation numbers $n_i$ and the exact HOMO. The first condition fixes the KS potential difference $\Delta v_s$, while the second fixes its onset $\Bar{v}_s = \frac{v_{s,1}+v_{s,2}}{2}$ (see Eq.~\eqref{eq:single_electron_eigenvalues}).

Finding $\Delta v_s$ that yields the exact $\Delta n$ corresponds to solving the inverse Kohn-Sham equation, which is generally not a numerically easy task\cite{vanLeeuwen1994,Wu2003,Gaiduk2013,Kumar2019,Kanungo2019,Nam2021,Aouina2023,Herbst2025,Kaiser2025}.
In the Hubbard dimer the solution of the inverse Kohn-Sham equation can be done in two ways:
\begin{enumerate}
    \item By inverting analytically Eq.~\eqref{eq:N=1_Delta_n_2}, we find the unique $\Delta v_s$ for each $\Delta n$:
    \beq
    \Delta v_s = \frac{2t \Delta n}{\sqrt{4-\Delta n ^2}} \label{eq:Delta_vs2}
    \eeq
    where $\Delta n$  is determined from the solution of the Hubbard dimer for each $(\Delta v, U)$ value.
    \item Using an iterative numerical scheme as done in \cite{Kety2024}
\begin{enumerate}
    \item We initialize the KS potential $v_s^{(0)}$ (the best choice is the Hartree-exchange potential as a starting point).

    \item At each iteration $k$, we compute the occupations $n_{i,s}^{(k)}$ with the potential $v_s^{(k)}$, and we compare it to the exact occupations $n_i$.

    \item We construct the new potential $v_s^{(k+1)} = v_s^{(k)} + \alpha (n_s^{(k)} - n)$, and repeat until convergence.
\end{enumerate}
\end{enumerate}
The iterative scheme is easily adaptable for larger models, like the tetramer, where an analytical relation like~\eqref{eq:Delta_vs2} is not at hand.

We find that the choice of the initial $v_s^{(0)}$ has a large impact on the convergence of the iterative scheme. Since the KS eigenvalues strongly depend on $\Delta n$ as $\Delta v\to \infty$, step (b) requires progressively higher numerical accuracy.
This rapidly becomes prohibitive if the initial KS potential is not properly chosen. 
This also explains why  in Ref. \cite{Kety2024} the derivative discontinuity diverges instead of going to zero for $\Delta v \to \infty$.

\section{The $G_0W_0$ approximation}

\subsection{The $G_0W_0$ self-energy}\label{app:G0W0_self}

The RPA screening $W_{0,ij}(\omega)$ is given by the  Hubbard potential $U\delta_{ij}$ plus a polarization part:
\beq
    W^p_{0,ij}(\omega) = (-1)^{i-j}\left[ \frac{A^\text{RPA} U^2}{\omega-\Omega^\text{RPA}+i\eta} - \frac{A^\text{RPA} U^2}{\omega+\Omega^\text{RPA}-i\eta} \right]
    \label{eq:WpRPA}
\eeq
where 
\begin{align} 
A^\text{RPA}=& \frac{t}{\Omega^\text{RPA}\sqrt{1+D^2}}, \\ 
D =& \frac{\Delta v^\text{eff}}{2t}, \\ \Omega^\text{RPA} = & \sqrt{4t^2(1+D^2) + \frac{4tU}{\sqrt{1+D^2}}}\label{eq:OmegaRPA} \,\,.
\end{align}
Since $E_g^\text{eff}=2t\sqrt{1+D^2}$, the screening amplitude $A^\text{RPA}$ is inversely proportional to $(\Omega^\text{RPA}E_g^\text{eff})$.

Performing the frequency convolution integral between $G_0(\w)$ and $W^p_{0}(\omega)$
in the complex plane gives the correlation contribution to the $GW$ self-energy: 
\begin{align}
    \Sigma^{c,G_0W_0}_{ij}(\omega) =& A^\text{RPA} U^2 (-1)^{i-j} \left[ \frac{\phi_{-,i}\phi_{-,j}}{\omega - (\varepsilon^\text{eff}_- -\Omega^\text{RPA})-i\eta} \right. \nonumber \\
    &+ \left. \frac{\phi_{+,i}\phi_{+,j}}{\omega - (\varepsilon^\text{eff}_+ +\Omega^\text{RPA})+i\eta} \right].
\label{eq:G0W0_self}
\end{align}
where $\phi_{\pm,i} = \langle i|\pm\rangle$ are the mean-field eigenstates~\eqref{eq:N=1_eigenstates} projected on the site basis. Eq.~\eqref{eq:G0W0_self} for the Hubbard dimer has  therefore the same form as the generic expression~\eqref{eq:GW_self_schematic}.

We can split the correlation self-energy~\eqref{eq:G0W0_self} 
into the sum of two terms deriving from the coupling with occupied (hole) or empty (electron) states,  $\Sigma^{c,G_0W_0}=\Sigma^{c,h} + \Sigma^{c,h}$. Their expectation values evaluated on the mean-field HOMO eigenstate $\ket{-}$ are given by:
\begin{align}
    \bra{-}\Sigma^{c,h}(\varepsilon^\text{eff}_-)\ket{-} &= \sum_{ij} \frac{A^\text{RPA} U^2 (-1)^{i-j}}{\Omega^\text{RPA}}(\phi_{-,i}\phi_{-,j})^2 \nonumber \\
    &= \frac{A^\text{RPA} U^2}{\Omega^\text{RPA}}\cos^2(2\rho^\text{eff}) = \frac{A U^2}{\Omega^\text{RPA}}\left(\frac{\Delta n^\text{eff}}{2}\right)^2
    \label{eq:Sigma_eh_G0W0}
\end{align}
\begin{align}
    \bra{-}\Sigma^{c,e}(\varepsilon^\text{eff}_-)\ket{-} &= \sum_{ij} \frac{A^\text{RPA} U^2 (-1)^{i-j}}{E_g^\text{eff} + \Omega^\text{RPA}} \phi_{-,i}\phi_{-,j}\phi_{+,i}\phi_{+,j} \nonumber \\
    &= -\frac{A^\text{RPA} U^2}{E_g^\text{eff}+\Omega^\text{RPA}} \sin^2(2\rho^\text{eff})  \nonumber \\
    &= \frac{A^\text{RPA} U^2}{E_g^\text{eff}+\Omega^\text{RPA}}\left( \left(\frac{\Delta n^\text{eff} }{2}\right)^2 -1 \right).
\end{align}

The corresponding $Z$ factor is identical for the HOMO and LUMO states, and reads:
\beq
    Z^{G_0W_0} = \left[ 1 + A^\text{RPA}U^2 \left( \frac{1-(\Delta n^\text{eff}/2)^2}{(E_g^\text{eff} + \Omega^\text{RPA})^2} + \frac{(\Delta n^\text{eff}/2)^2}{(\Omega^\text{RPA})^2} \right) \right]^{-1}
    \label{eq:Z_G0W0}
\eeq

For a spin-unrestricted mean-field starting point, the $GW$ self-energy involves the coupling between the spin-dependent charged excitation with a spin-conserving neutral excitation: $\Sigma^{\mathrm{xc},G_0W_0}_\sigma=iG_{0,\sigma}(W_{0,\uparrow}+W_{0,\downarrow})$. In the magnetic regime, $W_{0,\uparrow}$ and $W_{0,\downarrow}$ have different poles $\Omega^\text{RPA}_\sigma$ and amplitudes $A^\text{RPA}_\sigma U^2$, and the relations~\eqref{eq:expval_Sigma_G0W0} can be generalized to:
\begin{align}
    \Sigma^{c,h}_{\alpha\alpha}(\varepsilon_\alpha^\text{eff}) = & \sum_{\sigma'=\uparrow,\downarrow}\frac{A^\text{RPA}_{\sigma'}U^2}{\Omega^\text{RPA}_{\sigma'}}\left(\Delta n^\text{eff}_\sigma\right)^2, \\
    \Sigma^{c,e}_{\alpha\alpha}(\varepsilon_\alpha^\text{eff}) = & \sum_{\sigma'=\uparrow,\downarrow}\frac{A^\text{RPA}_{\sigma'}U^2}{E_{g,\alpha}^\text{eff}+\Omega^\text{RPA}_{\sigma'}}\left( \left(\Delta n^\text{eff}_\sigma\right)^2 -1 \right)
\label{eq:expval_Sigma_G0W0_UHF}
\end{align}
where $\alpha = (-,\sigma)$.

\subsection{Full solution of the Dyson equation vs. linearized quasiparticle equation}\label{app:QPA}

In the $G_0W_0$ approach, the QP energies can be determined from the positions of the QP peaks in the spectral function or from the linearized QP equation~\eqref{eq:QPA}.
The spectral function is related to the one-body Green's function, which can be obtained as a solution of the Dyson equation~\eqref{eq:Dyson1GF}. In the mean-field basis, 
the Dyson equation becomes a matrix equation for each frequency.

The search of the QP energies in the spectral function obtained by solving the Dyson equation is numerically cumbersome, since it requires spanning a wide range of frequencies. However, performing first a calculation using the linearized formula in order to narrow the search of the HOMO and LUMO  makes it much easier. 

\begin{figure}
 \centering
    \includegraphics[width=1.0\linewidth]{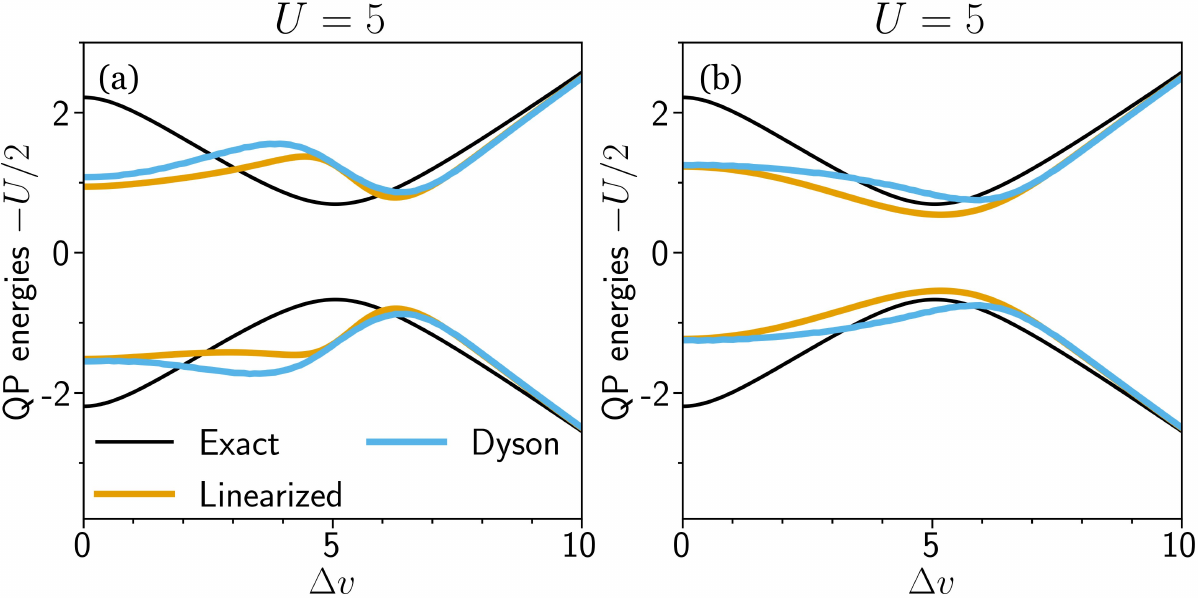}
    \caption{HOMO-LUMO gap within the $G_0W_0$ approximation for the KS (a) and RHF (b) starting points. The linearized QP scheme~\eqref{eq:QPA} is compared to solving the Dyson equation for $\Sigma_{\mathrm{xc}}^{G_0W_0}$.}
    \label{fig:Dyson_vs_QPA}
\end{figure}

Fig.~\ref{fig:Dyson_vs_QPA} reveals that, for both KS and RHF starting points, the full solution of the Dyson equation and the corresponding identification of peaks in the spectral functions give QP energies that differ from the result of the linearized QP equation~\eqref{eq:QPA} for a wide range of $\Delta v$. The error mainly comes from neglecting the off-diagonal elements of the self-energy in the mean-field basis~\eqref{eq:Spectral_diagonal_approximation}, rather than from the frequency linearization in the diagonal approximation.

\subsection{Absolute energies}\label{app:absolute_energy_GW}

As observed by Lars Hedin\cite{Hedin1999}, a self-energy of the form~\eqref{eq:GW_self_schematic} depends on the  energy scale of the starting-point ingredients $\varepsilon_{e,h}$.
A global shift $\Delta E$ of the mean-field energies, which are the poles  of $G_0$, generally leads to a shift $(1-Z)\Delta E$ in the $GW$ QP energies obtained from Eq.~\eqref{eq:QPA}.
However, in the Hubbard dimer, the renormalization factors for the occupied and empty states are the same $Z_+=Z_-$. Therefore, even an arbitrary shift  $\Delta E$ does not affect the QP energy differences.

The exact HOMO and LUMO peaks in the Hubbard dimer are centered around $U/2$ (see Fig.~\ref{fig:ExactSpectral}), which we define as the Fermi energy.
One can show that, for symmetry reasons, given a starting point whose Fermi energy is $U/2$, the $GW$ QP energies have the same Fermi energy.
This explains why the RHF and UHF schemes, whose energies are centered around $U/2$, lead to $GW$ QP energies that are centered around $U/2$ as well (see Fig.~\ref{fig:G0W0_KSvsRHF_dimer_1D}(a)and Fig.~\ref{fig:G0W0_UHF_dimer_1D}).
On the contrary, by imposing that the lowest KS eigenvalue matches the exact HOMO, the KS Fermi energy is lower than $U/2$, and the same is the $G_0W_0$ Fermi energy (see Fig.~\ref{fig:G0W0_KSvsRHF_dimer_1D}(a)).

\section{The $G_0W$ approximation}

\subsection{The exact screned interaction $W$}\label{app:exactW}

The exact $W$ is obtained from Eq.~\eqref{eq:W_wrt_chi} through  the density-density response function $\chi$. 
Analogously to the one-body Green's function, see Eq.~\eqref{eq:Lehmann}, $\chi$ can be written in a Lehmann representation in terms of the eigenstates obtained from  the diagonalization of the Hamiltonian of the Hubbard dimer for $N=2$, 
For the details, see e.g. Ref. \cite{ElSahili2024}.
$\chi$ accounts for the transitions between the ground-state $\ket{\Psi_0}$ and the three excited states $\ket{\Psi_s}$. The transition with the first excited state $\ket{\Psi_1}$ gives a vanishing contribution.
Therefore, one has:
\beq
    \chi_{ij}(\omega) = \sum_{s=2,3} A_{s,ij} \left[ \frac{1}{\omega - \Omega_s+i\eta} - \frac{1}{\omega + \Omega_s-i\eta} \right]
    \label{eq:exact_chi}
\eeq
with $\Omega_s = E_s-E_0$ and
\beq
    A_{s,ij} = \sum_{\sigma\sigma'}\bra{\Psi_0} \hat{c}^\dagger_{i\sigma}\hat{c}_{i\sigma}\ket{\Psi_s} \bra{\Psi_s} \hat{c}^\dagger_{j\sigma'}\hat{c}_{j\sigma'}\ket{\Psi_0}.
\eeq
The KS non-interacting response function $\chi_0$
can be similarly expressed in terms of the KS eigenstates.

Despite the asymmetry between the two sites, both $\chi_0$ and $\chi$ are such that $\chi_{ij}=(-1)^{i-j}\chi_{11}$. We note $A_s=A_{s,11}$.

The polarization part $W^p_{ij} = U^2 \chi_{ij}$ of screened interaction $W$ calculated from the exact $\chi$ ~\eqref{eq:exact_chi} takes an expression analogous to Eq.~\eqref{eq:WpRPA}, where the sum  is now performed over the two poles.

Therefore, Eq.~\eqref{eq:expval_Sigma_G0W0} can be straightforwardly generalized to the exact $W$:
\begin{equation}
\begin{split}
    \bra{-}\Sigma^{c,h}(\varepsilon^\text{eff}_-)\ket{-} = & \sum_s\frac{A_s U^2}{\Omega_s}\left(\frac{\Delta n^\text{eff}}{2}\right)^2 \\
    \bra{-}\Sigma^{c,e}(\varepsilon^\text{eff}_-)\ket{-} = & 
    \sum_s\frac{A_s U^2}{E_g^\text{eff}+\Omega_s}\left( \left(\frac{\Delta n^\text{eff}}{2}\right)^2 -1 \right),
\label{eq:expval_Sigma_G0W_app}
\end{split}
\end{equation}
and the resulting $Z$ factor reads:
\beq
    Z^{G_0W} = \left[ 1 + \sum_s A_s U^2 \left( \frac{1-(\Delta n^\text{eff}/2)^2}{(E_g^\text{eff} + \Omega_s)^2} + \frac{(\Delta n^\text{eff}/2)^2}{(\Omega_s)^2} \right) \right]^{-1}.
    \label{eq:Z_G0W}
\eeq
In both the self-energy and the $Z$ factor, the state $s=2$ largely dominates.

\subsection{Calculation of $f_{\mathrm{xc}}$}\label{app:fxc}

The exact xc kernel $f_{\mathrm{xc}}$ is obtained by inversion of~\eqref{eq:DysonChi} using the exact $\chi$ and the KS polarizability $\chi_0$: $f_{\mathrm{xc}}=\chi_0^{-1}-\chi^{-1}-U$.
In the Hubbard dimer, $\chi_0$ and $\chi$ are however two non-invertible 2$\times$2 matrices, which makes $f_{\mathrm{xc}}$ in general ill-defined. 
As it was already pointed out in the symmetric dimer\cite{Aryasetiawan2002,ElSahili2024}, both $\chi_0$ and $\chi$ are diagonal in the bonding/antibonding (b/ab) basis with a zero eigenvalue for the ab state. As a consequence, only the ab/ab element of $f_{\mathrm{xc}}$ is well-defined:
\beq
    f_{\mathrm{xc}}^\text{ab/ab} = (\chi_0^\text{ab/ab})^{-1} - (\chi^\text{ab/ab})^{-1} - U
    \label{eq:abab_fxc}
\eeq
Since $\chi_{0,ij}=(-1)^{i-j}\chi_{0,11}$, then $\chi_0^\text{ab/ab}=2\chi_{0,11}$ (the same holds for $\chi$). Denoting $A_0=(1-(\Delta n/2)^2)/2$ and $A_s$ the amplitudes of $\chi_0$ and $\chi$ for the respective poles $\Omega_0=\varepsilon^\text{KS}_+-\varepsilon^\text{KS}_-$ and $\Omega_s=E_s-E_0$, we find analytically that $f_{\mathrm{xc}}^\text{ab/ab}$ has the form~\eqref{eq:explicit_fxc}, where the three coefficients are explicit:
\begin{align}
    C_1 = & -\frac{\Omega_0}{4A_0} + \sum_s\frac{A_s\Omega_s^3}{4X^2}-U \\
    C_2 = & \frac{1}{4A_0 \Omega_0} - \frac{1}{4X} \\
    C_3 = & \frac{A_2A_3}{8\omega_0 X^3}\Omega_2\Omega_3(\Omega_2^2-\Omega_3^2)^2
\end{align}
with
\beq
    \omega_0 = \sqrt{\Omega_2\Omega_3\frac{Y}{X}}
\eeq
and $X = \sum_s A_s\Omega_s$ and $Y=\sum_sA_s\Omega_{\Bar{s}}$ ($\Bar{s}=3$ if $s=2$ and vice-versa).

\subsection{The $G_0\tilde W$ self-energy}\label{app:G0Wtilde_self}

Comparing Eqs.~\eqref{eq:W} and~\eqref{eq:Wtilde}, $\Sigma^{\mathrm{xc},G_0\tilde W}=iG_0\tilde W$ is the sum of $\Sigma^{\mathrm{xc},G_0W}$ and a correction $\Delta \Sigma^{c,G_0\Tilde{W}}$ due to the external $f_{\mathrm{xc}}$. This correction requires calculating the matrix multiplication in the site basis between $f_{\mathrm{xc}}$ and $\chi$:
\beq
    [f_{\mathrm{xc}}\chi]_{ij}(\omega) = (-1)^{i-j}f_{\mathrm{xc}}^\text{ab/ab}\chi_{11}
    \label{eq:fxc_times_chi}
\eeq
We call $\Sigma^{c,C_1}$, $\Sigma^{c,C_2}$ and $\Sigma^{c,C_3}$ respectively the contributions of the static, quadratic and pole terms of $f_{\mathrm{xc}}^\text{ab/ab}$ (see Eq.~\eqref{eq:explicit_fxc}).

The static contribution $\Sigma^{c,C_1}$ has the same form as $\Sigma^{c,G_0W}$ where $U^2$ is replaced by $C_1 U$.
Similarly, the quadratic contribution $\Sigma^{c,C_2}$ has a term identical to $\Sigma^{c,G_0W}$ where $U^2$ is replaced by $C_2 U$ and where the amplitude $A_{s,ij}$ is replaced by $A_{s,ij}\Omega_s^2$. $\Sigma^{c,C_2}$ also has a static and local term that reads:
\begin{align}
    \Delta \Sigma^c &= -2 C_2 U \frac{n_i}{2}\delta_{ij} \sum_s A_{s}\Omega_s \\
    &= \left(2C_2 \sum_s A_{s} \Omega_s\right) \Sigma^{\mathrm{x}},
\end{align}
which is proportional to the exchange self-energy. Since this term arises from the occupied state of $G_0$, it is responsible for the asymmetry between $\Sigma^h$ and $\Sigma^e$ in $G_0\tilde W$, and therefore between the HOMO and LUMO corrections.

Finally, the pole term of $f_{\mathrm{xc}}^\text{ab/ab}$ reads
\begin{align}
     \Sigma_{ij}^{c,C_3}(\omega) = i(-1)^{i-j}U \hspace{-0.3cm} \sum_{s,\pm,\pm',\pm''} \int \frac{d\omega'}{2\pi} f_{ij,s}^{\pm, \pm', \pm''}(\omega, \omega') e^{i\omega'0^+}
\end{align}
where $\pm,\pm'$ and $\pm''$ are three independent indices that can be either 1 or -1, accounting for the resonant and anti-resonant poles of $G_0$, $\chi_{11}$ and $f_{\mathrm{xc}}^\text{ab/ab}$ respectively, and
\begin{align}
    f_{ij,s}^{\pm, \pm', \pm''}(\omega, \omega') = \frac{\phi_{\pm,i}\phi_{\pm,j}}{\omega+\omega'-\epsilon_\pm\pm i0^+}\\
    \frac{\pm'A_{s,11}}{\omega'\mp'\Omega_s\pm' i0^+}\frac{\pm''C_3}{\omega' \mp''\omega_0\pm'' i0^+}.
\end{align}
This is done by applying the residue theorem in the complex plane for all combinations of $s,\pm,\pm'$ and $\pm''$.
For a given value of $s$, this leads to 8 combinations, two of which (where either all poles lie in the lower half or the upper half of the complex plane) lead to a vanishing integral. Among the resulting 6 terms, half contribute to $\Sigma^e$ and the other half to $\Sigma^h$. They can be simplified, which leads to the final formula for the $G_0\tilde W$ self-energy:
\begin{equation}
\begin{split}
    \Sigma^{c,h}_{\alpha\alpha}(\varepsilon^\text{eff}_\alpha) = & \sum_{s=2,3} U A_s a_s\left(\frac{\Delta n^\text{eff}}{2}\right)^2 + \Delta \Sigma^c \\
    \Sigma^{c,e}_{\alpha\alpha}(\varepsilon^\text{eff}_\alpha) = & \sum_{s=2,3} U A_s b_s \left(1- \left(\frac{\Delta n^\text{eff}}{2}\right)^2 \right),
\label{eq:expval_Sigma_G0Wtilde}
\end{split}
\end{equation}
where
\begin{align}
    a_s &= \frac{U+C_1+C_2\Omega_s^2}{\Omega_s} - \frac{2 C_3}{\Omega_s\omega_0}\\
    b_s &= \frac{U+C_1+C_2\Omega_s^2}{E_g^\text{eff}+\Omega_s} + \frac{2 C_3(E_g^\text{eff}+\Omega_s+\omega_0)}{(E_g^\text{eff}+\Omega_s)(E_g^\text{eff}+\omega_0)(\Omega_s+\omega_0)}.
\end{align}

In $G_0W_0$ and $G_0W$, the only couplings in the self-energy are between a negative (resp. positive) charged excitation of $G_0$ and a positive (resp. negative) neutral excitation from $W$ (see e.g. Eq.~\eqref{eq:G0W0_self}). This means that $\Sigma^c$ has poles only at $\varepsilon_--\Omega_s$ and $\varepsilon_++\Omega_s$ (see Eq.~\eqref{eq:GW_self_schematic}).
In $G_0\tilde W$, the inclusion of the poles of $f_{\mathrm{xc}}$ leads to additional couplings between $\varepsilon_{\pm}$, $\pm\Omega_s$ and $\pm\omega_0$, and in particular the couplings $\varepsilon_-+\Omega_s$ and $\varepsilon_+-\Omega_s$ are present in the self-energy.

\section{$GW$ approximations in the asymmetric tetramer}
\subsection{$G_0W_0$}\label{app:G0W0tetramer}

\begin{figure}
 \centering
    \includegraphics[width=1.0\linewidth]{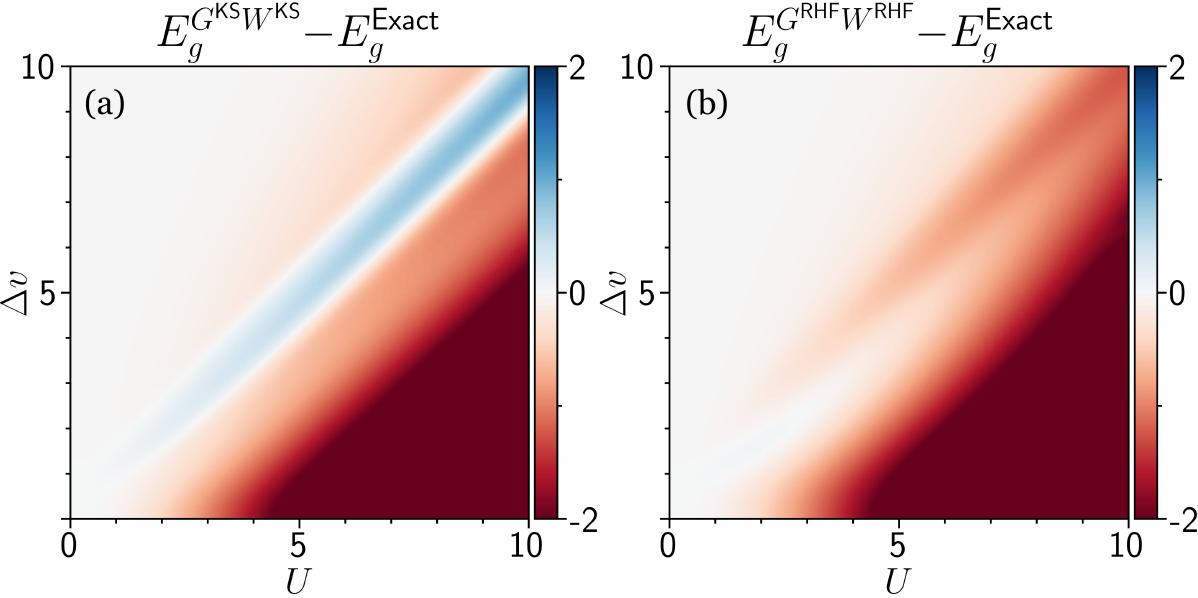}
    \caption{HOMO-LUMO gap within the $G_0W_0$ approximation in the asymmetric tetramer, (a) using $G^\text{KS}$ and (b) $G^\text{RHF}$.}
    \label{fig:G0W0_Tetramer}
\end{figure}

In the half-filled asymmetric tetramer (4 sites, 4 electrons), the diagonalization of the exact Hamiltonian is done numerically.
The KS and RHF schemes yield four spin-degenerate eigenvalues, and the RPA screening has therefore four resonant poles. The poles and amplitudes of $W_0$ are obtained by solving the Casida equation\cite{Casida1995}. The $G_0W_0$ self-energy is given by the general formula~\eqref{eq:GW_self_schematic}. 
We find that the resulting gap error is lower than in the dimer for the KS starting point and has smaller variations (Fig.~\ref{fig:G0W0_Tetramer} left), while it is larger for the RHF starting point and has larger variations (right).

\subsection{$G_0W$}\label{app:G0Wtetramer}

\begin{figure}
 \centering
    \includegraphics[width=1.0\linewidth]{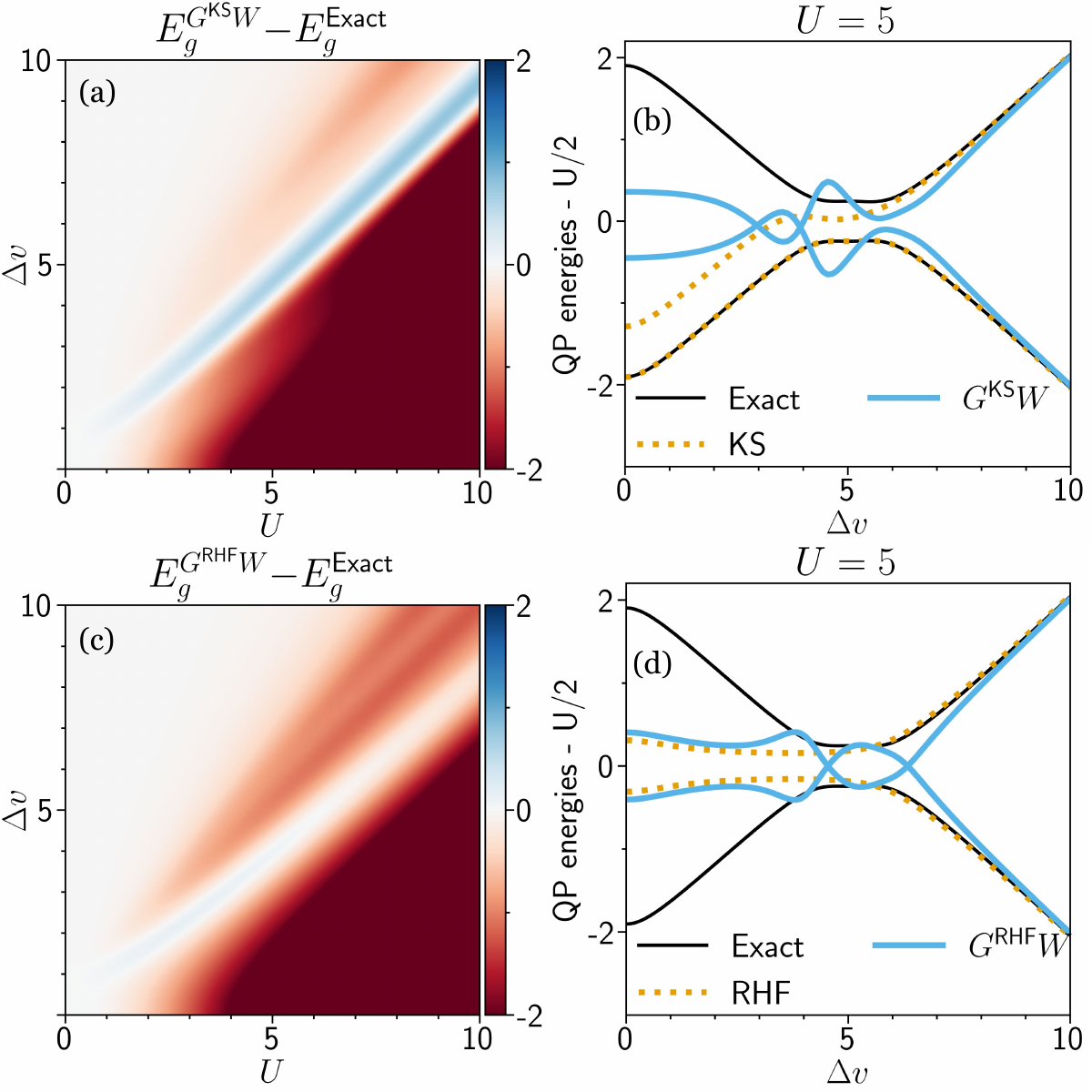}
    \caption{HOMO-LUMO gap within the $G_0W$ approximation in the asymmetric tetramer in the $(\Delta v, U)$ plane (a-c) and for the $U=5$ cut (b-d), for the KS (a-b) and RHF (c-d) starting points.}
    \label{fig:G0W_Tetramer}
\end{figure}

The 35 poles and amplitudes of the exact $W$ can be numerically obtained in the asymmetric tetramer from the 36 (N=4)-electron eigenstates.
The $G_0W$ approximation with both the KS and RHF starting points (Fig.~\ref{fig:G0W_Tetramer} a-c) performs similarly or better in the tetramer than in the dimer for $\Delta v \lesssim U$. However, the gap is highly underestimated in high correlation regime, and a 1D cut (b-d) shows that the gap closes twice, revealing an even stronger over-correction to the starting point as in the dimer. The $\Delta v \sim U$ region is however qualitatively very different for KS and RHF: the double crossings happen at much lower energy for KS and strong overestimations of the gap for one starting point match with strong underestimations for the other starting point. This echoes the previous observation made in Sec.~\ref{sec:exactW} that $G_0W$ depends more strongly on the starting point than $G_0W_0$.

\subsection{The UHF starting point}\label{app:G0W0_UHF}

\begin{figure}
 \centering
    \includegraphics[width=1.0\linewidth]{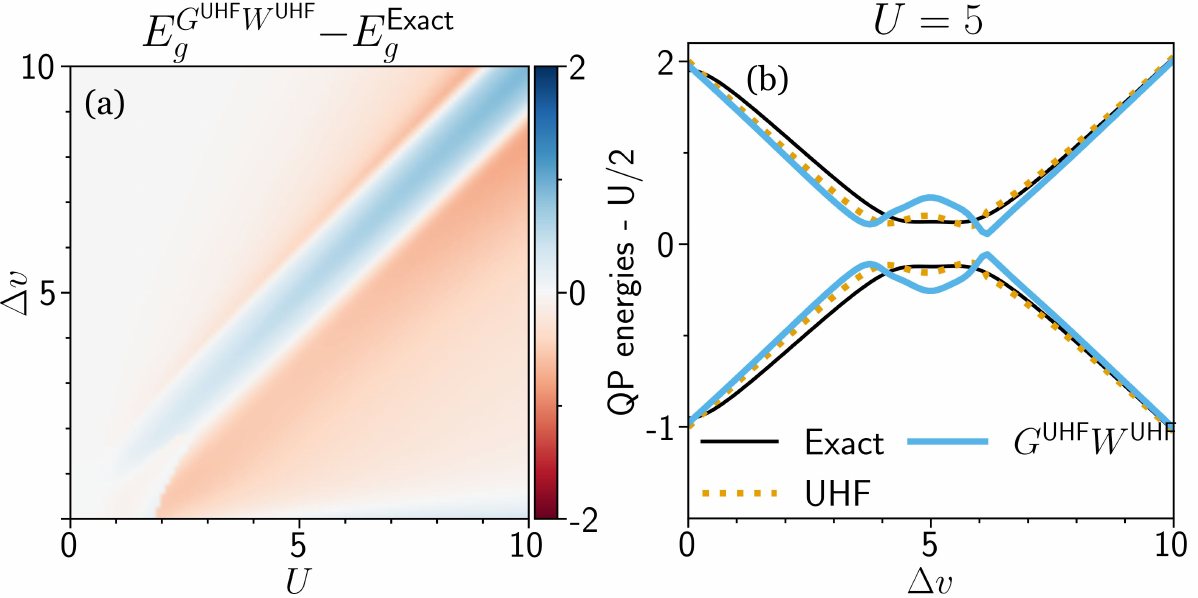}
    \caption{HOMO-LUMO gap within the $G_0W_0$ approximation for the UHF starting point in the asymmetric tetramer in the $(\Delta v, U)$ plane (a) and for the $U=5$ cut (b)}
    \label{fig:UHF_Tetramer}
\end{figure}

As in the dimer, the bare UHF energies successfully reproduce the HOMO and LUMO in all regimes, while the $G_0W_0$ correction only worsens this results, especially at $\Delta v \sim U$ (Fig.~\ref{fig:UHF_Tetramer}b). UHF remains however a much better starting point for $G_0W_0$ than KS or RHF, and leads to a globally small gap error across the $(\Delta v, U)$ plane (compare Fig.~\ref{fig:UHF_Tetramer}a and~\ref{fig:G0W0_Tetramer}).

\bibliography{biblio}

\end{document}